\documentclass[letterpaper]{article}
\usepackage[preprint]{aaai2027}
\usepackage[hyphens]{url}  
\usepackage{graphicx} 
\usepackage{natbib}  
\usepackage{caption} 
\usepackage{amsmath}
\usepackage{amsthm}
\usepackage{amssymb}
\usepackage{bm}
\usepackage{dsfont}
\usepackage{xspace}
\usepackage{booktabs}
\usepackage{subcaption}

\usepackage[ruled,vlined,linesnumbered]{algorithm2e}

\usepackage[capitalise]{cleveref}
\crefname{equation}{}{}

\DeclareCaptionStyle{ruled}{labelfont=normalfont,labelsep=colon,strut=off} 

\newtheorem{theorem}{Theorem}
\newtheorem{lemma}[theorem]{Lemma}
\newtheorem{proposition}[theorem]{Proposition}

\theoremstyle{definition}

\theoremstyle{remark}
\newtheorem{remark}{Remark}
\newtheorem{example}{Example}

\newcommand{\sentence}{\Gamma}

\newcommand{\weight}{w}
\newcommand{\negweight}{\bar{w}}
\newcommand{\wfomc}{WFOMC\xspace}
\newcommand{\wfoms}{WFOMS\xspace}
\newcommand{\symwfomc}{\ensuremath{\mathsf{WFOMC}}}

\newcommand{\fotwo}{\ensuremath{\mathbf{FO}^2}\xspace}
\newcommand{\ctwo}{\ensuremath{\mathbf{C}^2}\xspace}

\newcommand{\ufotwo}{\ensuremath{\mathbf{UFO}^2}\xspace}
\newcommand{\fotwocc}{\ensuremath{\mathbf{FO}^2_{\textrm{CC}}}\xspace}
\newcommand{\ctwomod}{\ensuremath{\mathbf{C}^2_{\textrm{mod}}}\xspace}
\newcommand{\indicator}[1]{\mathds{1}\left\{#1\right\}}

\newcommand{\real}{\mathbb{R}}

\newcommand{\fomodels}[2]{\ensuremath{\mathcal{M}_{#1, #2}}}
\newcommand{\typeweight}[1]{\mathcal{W}(#1)}

\newcommand{\unittensor}{\boldsymbol{\delta}}

\newcommand{\vecK}{\mathbf{K}}

\newcommand{\vecc}{\mathbf{c}}

\newcommand{\incwfomc}{\textsc{IncrementalWFOMC}\xspace}

\newcommand{\oldwms}{\textsc{WMS}\xspace}
\newcommand{\ourSampler}{\textsc{FastWMS}\xspace}
\newcommand{\hattau}{\ensuremath{\sigma}}
\newcommand{\hatpi}{\ensuremath{\rho}}
\newcommand{\partialstruct}{\ensuremath{\mathcal E}}
\newcommand{\realtypes}{\ensuremath{\mathcal T}}

\title{Practical Lifted Sampling for Two-Variable Logic with Counting Quantifiers}
\author{
  Kuncheng Zou\textsuperscript{\rm 1},
  V\'{a}clav K\r{u}la\textsuperscript{\rm 2},
  Yuanhong Wang\textsuperscript{\rm 1}\thanks{Corresponding authors.},
  Yuyi Wang\textsuperscript{\rm 3},
  Yi Chang\textsuperscript{\rm 1}\footnotemark[1],
  Ond\v{r}ej Ku\v{z}elka\textsuperscript{\rm 2}
}
\affiliations{
  \textsuperscript{\rm 1}School of Artificial Intelligence, Jilin University\\
  \textsuperscript{\rm 2}Faculty of Electrical Engineering, Czech Technical University in Prague\\
  \textsuperscript{\rm 3}CRRC Zhuzhou Institute \& Tengen Intelligence Institute\\
  zoukc25@mails.jlu.edu.cn, kulavacl@fel.cvut.cz, lucienwang@jlu.edu.cn\\
  yuyiwang920@gmail.com, yichang@jlu.edu.cn, ondrej.kuzelka@fel.cvut.cz
}

\begin{document}
\maketitle
\begin{abstract}
  Constrained sampling aims to generate structured objects that satisfy hard global requirements while following a prescribed distribution. First-order logic provides a compact language for expressing such requirements, and weighted first-order model sampling (WFOMS) turns it into a general sampling framework. Although WFOMS is known to be tractable for the two-variable fragment with counting quantifiers $\mathbf{C}^2$, an expressive syntactic subclass of first-order logic, the previous lifted sampler (\oldwms{}) makes many expensive calls to a weighted first-order model counter for each sample. We therefore introduce \textsc{FastWMS}, an exact lifted sampler for weighted $\mathbf{C}^2$ models. \textsc{FastWMS} exploits symmetries in WFOMS to group exponentially many partially generated models into polynomially many compact summaries, allowing the total weights of their valid completions to be computed once during preprocessing and reused across samples. Preprocessing stores the intermediate weights of a single lifted count. For a fixed sentence under unit-cost arithmetic, sampling all element types and pairwise relations then takes worst-case-optimal $O(n^2)$ time. Including preprocessing, \textsc{FastWMS} is up to three orders of magnitude faster than \oldwms{} for batches of 1,000 models and handles full-\ctwo{} instances that the previous sampler cannot process in practice. Compared with the knowledge-compilation sampler KUS, \textsc{FastWMS} often requires less preprocessing and scales to larger domains, although KUS reaches larger four-type Stable Roommates instances.
\end{abstract}

\section{Introduction}
\label{sec:intro}

Many applications require samples of structured objects subject to hard global constraints.
A sampled graph may have to satisfy degree and coloring requirements, a matching may have to be stable, and a possible world of a probabilistic relational model must obey its logical rules.
First-order logic (FOL) provides a compact language for specifying such objects.
An FOL sentence describes the admissible structures over a finite domain $[n]$, while predicate weights express preferences among these structures.
Weighted first-order model sampling (\wfoms) then draws each model with probability proportional to its weight~\citep{wang2024lifted}; setting all weights to one gives uniform sampling.
This framework covers possible-world sampling for Markov logic networks~\citep{richardson2006markov}, uniform or weighted generation of constrained graphs~\citep{cooper2007sampling,GaoW17}, and uniform generation of stable matching and stable roommates with bounded preference classes~\citep{kuula2026first}.

The main computational challenge is to avoid reasoning separately about every ground element and relation.
Lifted inference exploits symmetries among indistinguishable domain elements and instead reasons about their types and multiplicities.
A logical fragment is called \emph{sampling liftable} if, for every fixed sentence in the fragment, a model can be sampled in time polynomial in the domain size $n$.
\citet{wang2024lifted} established sampling liftability for the two-variable fragment with counting quantifiers, \ctwo{}, complementing the corresponding lifted counting results~\citep{kuzelka2021weighted}.
Although \ctwo{} uses only two logical variables, its counting quantifiers can express local-degree requirements such as ``every vertex has exactly $k$ neighbors'' and ``every agent is matched to exactly one partner.''
It therefore covers many constraints that arise in combinatorial generation and probabilistic inference.

This tractability result, however, does not by itself provide a practical sampler.
During generation, the sampler repeatedly chooses which properties and relations should hold for the next element or pair of elements.
For each choice, the previous sampler, \oldwms{}~\citep{wang2024lifted}, invokes a weighted first-order model counting (\wfomc) oracle for the total weight of consistent models.
The resulting counting problems differ only in a few local choices, but the black-box interface does not expose this overlap.
Consequently, closely related computations are repeated within a sample and again across samples.
For expressive \ctwo{} instances, these repeated oracle calls dominate the runtime and leave a substantial gap between polynomial-time sampling liftability and practical exact sampling.

We close this gap with \ourSampler{}, an exact lifted sampler that separates one-time preprocessing from model sampling.
It builds a model gradually, deciding the properties of each element and the relations between pairs of elements.
To choose among the available options with the correct probabilities, it combines the weight of each option with the total weight of all valid ways to complete the model after that option; we call the latter its \emph{continuation weight}.
Instead of recomputing continuation weights throughout sampling, \ourSampler{} computes them once during preprocessing and amortizes the cost over all subsequent samples.

At first sight, this preprocessing seems infeasible because the number of partially generated models grows exponentially with the domain size.
Our key observation is that many partial models are equivalent: they differ only in the identities of otherwise indistinguishable elements and therefore admit the same possible completions.
We group these equivalent cases and represent each group by a compact summary that retains the current pivot and counts each kind of unmet requirement separately for elements whose relation to the pivot is decided or still pending.
For any fixed sentence, only polynomially many such summaries are needed, allowing a dynamic program to compute all necessary continuation weights in polynomial time.

This gives a practical exact sampler for \ctwo{}.
Like \oldwms{}, \ourSampler{} is domain-liftable. Its preprocessing replaces repeated \wfomc{} calls during generation.
A single lifted count supplies the stored weights. For a fixed sentence under unit-cost arithmetic, sampling all 1-types and 2-tables then takes $O(n^2)$ time.
Including preprocessing, \ourSampler{} is roughly three orders of magnitude faster than \oldwms{} for 1,000 fixed-point-free permutations at $n=10$ and handles full-\ctwo{} instances beyond its reach.
Against KUS~\citep{sharma2018knowledge}, which compiles a grounded CNF for uniform sampling, \ourSampler{} generally requires less preprocessing and reaches larger domains, while KUS remains faster on some highly structured instances.

\section{Related Work}
\label{sec:related}

\paragraph{Lifted sampling and enumeration.}
\citet{wang2024lifted,DBLP:conf/lics/WangP0K23,wangDomainLiftedSamplingUniversal2022} introduce \wfoms{} and prove sampling liftability for \ufotwo{}, \fotwo{}, and \ctwo{}.
Their sampler generates $1$-types and then $2$-tables sequentially, but invokes a \wfomc{} oracle as a black box.
This yields a polynomial-time sampler but hides overlap among counting queries.
\citet{meng2025model} use related type-level summaries for lifted model enumeration.
\ourSampler{} uses summaries to identify equivalent continuation counts and reuse them across samples.
Lifted Gibbs samplers exploit symmetry in conditional updates~\citep{venugopal2012gibbs}, while lifted importance samplers use proposals from compressed MLNs~\citep{venugopal2014importance}.

\paragraph{Lifted counting.}
Two lines of work count models without grounding the domain.
The reduction-based line first established domain-liftability for \ufotwo{}~\citep{vandenbroeckLiftedProbabilisticInference2011,Beame_2015} and then extended it to \fotwo{}~\citep{van2014skolemization}, \fotwocc{}, and \ctwo{}~\citep{kuzelka2021weighted}.
The domain-recursion line~\citep{broeckCompletenessFirstOrderKnowledge2011,KazemiKBP17} underlies the \incwfomc{} family~\citep{toth2023lifted,DBLP:conf/ecai/ZouMZ0KWC25} and the closely related \textsc{RecursiveWFOMC}~\citep{Meng2024}.
\citet{sun2026fast} extend this line to \ctwomod{} with preprocessing related to ours. Closed-form counts~\citep{malhotra2022closed} and bounds on the polynomial degree in terms of counting thresholds~\citep{KR2024-64} are also known. Counting formulas in lifted variable elimination likewise group interchangeable variables by multiplicity~\citep{milch2008lifted}.

\paragraph{Sampling from counts.}
A standard route from exact counting to exact sampling is self-reducibility~\citep{jerrum_random_1986}: choose one part of an object at a time, using counts of the valid completions to determine each conditional probability.
When a counting algorithm retains its intermediate tables, these choices can be generated by stochastic traceback without rerunning the entire count.
Our work applies this principle to compact lifted states rather than ground assignments.
In contrast, samplers based on knowledge compilation~\citep{sharma2018knowledge,gupta2019weighted} operate on a compiled representation of the grounded problem, which can be exponentially larger in the domain size.

\section{Preliminaries}
\label{sec:prelim}

We consider function-free first-order logic over a finite domain. We write $[n]=\{1,\ldots,n\}$ for the canonical domain of size $n$.
The fragment \fotwo{} consists of first-order sentences that use only two logical variables, conventionally denoted by $x$ and $y$, although the variables may be reused. The fragment \ctwo{} extends \fotwo{} with counting quantifiers $\exists^{=k}$, $\exists^{\neq k}$, $\exists^{\le k}$, and $\exists^{\ge k}$.
For example, $\exists^{=k}y:\varphi(x,y)$ holds at an element $a$ iff exactly $k$ elements $b$ satisfy $\varphi(a,b)$.
We write the standard existential quantifier $\exists$ as $\exists^{\ge 1}$.
In our unit-cost arithmetic RAM model, exact arithmetic, dictionary operations, and sampling from a constant-size distribution take $O(1)$ time. Each weight occupies one word.


\subsection{Weighted first-order model counting and sampling}

Let $\sentence$ be a first-order sentence over a finite predicate vocabulary $\mathcal{P}$.
The \emph{first-order model counting problem (FOMC)} asks to compute the number of models of $\sentence$ over a domain of size $n$.
The \emph{first-order model sampling problem (FOMS)} asks to sample a model of $\sentence$ over a domain of size $n$ uniformly at random.

Let $\weight, \negweight: \mathcal{P}\to\real_{\ge 0}$ be a pair of non-negative functions that assign weights to each predicate symbol $P\in\mathcal{P}$.
For a set $L$ of literals, define the \emph{weight of $L$} as
\[
  \typeweight{L}
  :=\prod_{P(\mathbf a)\in L}\weight(P)
   \prod_{\neg P(\mathbf a)\in L}\negweight(P).
\]
Denote by $\fomodels{\sentence}{n}$ the set of all models of $\sentence$ over the domain $[n]$.
The \emph{weighted first-order model counting problem (\wfomc)} is to compute
\[
  \symwfomc(\sentence,n,\weight,\negweight)
  :=\sum_{\mu\in\fomodels{\sentence}{n}}\typeweight{\mu}.
\]
Assume the weighted count is positive. The \emph{weighted first-order model sampling problem (\wfoms)} is to sample
$\mu\in\fomodels{\sentence}{n}$ with probability
\[
  \Pr[\mu;\sentence,n,\weight,\negweight]
  :=\frac{\typeweight{\mu}}
         {\symwfomc(\sentence,n,\weight,\negweight)}.
\]
\begin{example}
\label{ex:facility-location}
  Consider a facility-location problem over a finite domain $[n]$, where each element represents a candidate location.
  A location can be opened as a facility, or it can be served as a client location. We use unary predicates $F(x)$ and $C(x)$ to indicate that $x$ is an open facility or a client, respectively, and a binary predicate $S(x,y)$ to indicate that client $x$ is served by facility $y$.
  For fixed positive integers $m$, $k$, and $h$, suppose that exactly $m$ locations should be opened as facilities, every client must be assigned to exactly $k$ facilities for redundancy, and every facility must serve exactly $h$ clients.
  This can be expressed by the following \ctwo{} sentence with a global cardinality constraint:
  \begin{align}
    \Gamma_{\mathrm{fac}}
    &=
    \forall x:
    \bigl(
      F(x)\lor C(x)
    \bigr)
    \land
    \forall x:
    \neg\bigl(F(x)\land C(x)\bigr) \label{eq:facility-location-exclusive}\\
    &\quad\land
    \forall x\forall y:
    \bigl(
      S(x,y)\to C(x)\land F(y)
    \bigr)\label{eq:facility-location-served}\\
    &\quad\land
    \forall x:
    \bigl(
      C(x)\leftrightarrow \exists^{=k}y:S(x,y)
    \bigr)\label{eq:facility-location-client}\\
    &\quad\land
    \forall y:
    \bigl(
      F(y)\leftrightarrow \exists^{=h}x:S(x,y)
    \bigr)\label{eq:facility-location-facility}\\
    &\quad\land
    \exists^{=m}x:F(x).
  \end{align}
  The WFOMS instance $\bigl(\Gamma_{\mathrm{fac}}, n, \mathds{1}, \mathds{1}\bigr)$ uniformly samples feasible facility-location plans. Counting service links from either endpoint gives $(n-m)k=mh$, so fixing $n,k,h>0$ fixes $m$.
\end{example}

It is known that \wfomc{} and \wfoms{} for \ctwo{} can be solved in time polynomial in the domain size $n$~\citep{wang2024lifted,kuzelka2021weighted}, when the sentence $\Gamma$ and weights $(\weight,\negweight)$ are fixed; such fragments are called \emph{domain-liftable}, and the corresponding algorithms are called \emph{lifted} algorithms.

\paragraph{Normal form.}
Working with a normal form is convenient for both counting and sampling.
In this paper, we adopt a normal form of \ctwo{} based on the one used by \citet{wang2024lifted}\footnote{\citet{wang2024lifted} handled $\exists^{= q}x:U(x)$ by a separate unary cardinality constraint $|U| = q$, which is essentially the same as our approach.}:
\begin{equation}
\label{eq:c2-final-nf}
  \begin{aligned}
  \Gamma_{\forall}
  &\land
  \bigwedge_{i\in[m]}
  \forall x:\Bigl(
    A_i(x) \leftrightarrow \exists^{= r_i}y:R_i(x,y)
  \Bigr)\\
  &\land
  \bigwedge_{i\in[h]}
  \Bigl(
    \exists^{\diamond u_i}x:U_i(x)
  \Bigr)
  \end{aligned}
\end{equation}
Here $\Gamma_{\forall}=\forall x\forall y:\psi(x,y)$ with $\psi$ a quantifier-free \fotwo{} formula, $A_i/1$ and $U_i/1$ are unary predicates, $R_i/2$ is a distinguished binary predicate, $r_i$ and $u_i$ are fixed non-negative integers, and $\diamond\in\{=,\neq\}$.
For instance, the facility-location sentence $\Gamma_{\mathrm{fac}}$ in \cref{ex:facility-location} is already in the normal form.
The appendix reduces any \ctwo{} sampling instance to one normal-form instance or a finite mixture, with polynomial overhead in $n$.
W.o.l.g., we assume $\sentence_\forall$ contains all the predicates $A_i$, $R_i$, and $U_i$ in the normal form~\eqref{eq:c2-final-nf}, and there are no nullary predicates in $\sentence_\forall$.\footnote{This is without loss of generality. A fixed sentence has finitely many assignments to its nullary predicates. We choose an assignment with probability proportional to its literal weight times the weighted count of the residual sentence, then sample within that branch.}

\subsection{Type-based sampling approach}

We briefly review the type-based representation used by the existing lifted sampler for \ctwo{}, called \oldwms{}~\citep{wangDomainLiftedSamplingUniversal2022,DBLP:conf/lics/WangP0K23,wang2024lifted}.
\ourSampler{} builds on this representation and sampling framework~\citep{wang2024lifted}.

\paragraph{1-types and 2-tables.}
Given a quantifier-free \fotwo{} formula $\psi(x,y)$, a \emph{1-type} $\tau(x)$ is a maximally consistent conjunction of unary literals, where atoms such as $R(x,x)$ are treated as unary.  A \emph{2-table} $\pi(x,y)$ is a maximally consistent conjunction of binary literals; it contains literals in both directions, such as $R(x,y)$ and $R(y,x)$, or their negations.
We view types and tables as sets containing one literal per relevant atom.
We call a 1-type $\tau$ \emph{realizable} if $\tau(x)\models \psi(x,x)$.
Let $\realtypes$ denote the set of realizable 1-types.
Given 1-types $\tau$ and $\tau'$, a 2-table $\pi$ is \emph{realizable} w.r.t. $(\tau,\tau')$ if $\tau(x)\land\tau'(y)\land\pi(x,y)\models \psi(x,y)\land\psi(y,x)$.
We denote by $\Pi_{\tau\tau'}$ the set of all 2-tables realizable w.r.t. $(\tau,\tau')$.
For a 2-table $\pi$, let its \emph{transpose} be $\pi^\top(x,y):=\pi(y,x)$; then $\pi\in\Pi_{\tau\tau'}$ iff $\pi^\top\in\Pi_{\tau'\tau}$, and $\typeweight{\pi^\top}=\typeweight{\pi}$.

\begin{example}
  \label{ex:facility-location-types}
  In $\sentence_{\mathrm{fac}}$, each location is either a client or a facility, and $S(x,y)$ requires a client $x$ and a facility $y$.
  The realizable 1-types (omitting the forced literal $\neg S(x,x)$) are
  \begin{equation}\label{eq:facility-location-1types}
  \begin{aligned}
    \tau_F(x) = F(x)\land \neg C(x),
    \quad
    \tau_C(x) = \neg F(x)\land C(x),
  \end{aligned}
  \end{equation}
  and the 2-tables are
  \begin{align*}
    \pi_1(x,y) &= S(x,y)\land S(y,x),\\
    \pi_2(x,y) &= \neg S(x,y)\land S(y,x),\\
    \pi_3(x,y) &= S(x,y)\land\neg S(y,x),\\
    \pi_4(x,y) &= \neg S(x,y)\land\neg S(y,x).
  \end{align*}
  We have that $\Pi_{\tau_F\tau_F}=\Pi_{\tau_C\tau_C}=\{\pi_4\}$, $\Pi_{\tau_F\tau_C}=\{\pi_2,\pi_4\}$, and $\Pi_{\tau_C\tau_F}=\{\pi_3,\pi_4\}$.
\end{example}

Every model over $[n]$ uniquely determines realizable 1-types $\hattau_1,\ldots,\hattau_n\in\realtypes$ and realizable 2-tables $\hatpi_{ij}\in\Pi_{\hattau_i\hattau_j}$ for $1\le i<j\le n$. For a vocabulary of unary and binary predicates, these choices determine a model whenever they satisfy the counting constraints in~\cref{eq:c2-final-nf}.
\wfoms{} can therefore be viewed as sampling a consistent collection of 1-types and 2-tables.
For instance, sampling a model of the facility-location problem is equivalent to sampling $\hattau_i\in\{\tau_F,\tau_C\}$ for every $i\in[n]$ and $\hatpi_{ij}\in\Pi_{\hattau_i\hattau_j}$ for every $1\le i<j\le n$, such that 1) exactly $m$ elements $i$ satisfy $\hattau_i = \tau_F$, and 2) every client $i$ has exactly $k$ elements $j$ satisfying $S(i,j)$, and every facility $i$ has exactly $h$ elements $j$ satisfying $S(j,i)$.

\paragraph{Sequential sampling.}
For $t\in[n]$, write $\hatpi_{<t}=(\hatpi_{1t},\ldots,\hatpi_{t-1t})$ for its \emph{local structure}.
\oldwms{} first samples all 1-types and then the local structures in decreasing order of $t$, according to
\begin{equation*}
\begin{aligned}
  &\Pr[\hattau_1,\ldots,\hattau_n,(\hatpi_{ij})_{1\le i<j\le n}]=\\
  &\Pr[\hattau_1,\ldots,\hattau_n]
  \prod_{i=2}^{n}\Pr[\hatpi_{<i}\mid \hattau_1,\ldots,\hattau_n,\hatpi_{<i+1},\ldots,\hatpi_{<n}].
\end{aligned}
\end{equation*}

By exchangeability of the domain elements, the probability of a 1-type assignment depends only on the multiplicity of each 1-type.
Exploiting such symmetries to aggregate indistinguishable domain elements is a central principle of lifted inference~\cite{Beame_2015,milch2008lifted,tanya_braun_lifted_2016-1,nima_taghipour_completeness_2013}.
These multiplicities form a \emph{1-type configuration}.
\oldwms{} computes configuration probabilities in polynomial time using a \wfomc{} oracle, samples a configuration, and then uniformly samples a compatible assignment of 1-types~\cite{kuzelka2021weighted}.

When sampling $\hatpi_{<i}$, the previously sampled local structures for elements $j>i$ affect the remaining problem only through the \emph{residual counting constraints} they induce.
Elements with the same 1-type and residual constraints therefore remain interchangeable, yielding only polynomially many state configurations for a fixed sentence and establishing sampling liftability.
However, \oldwms{} invokes a lifted \wfomc{} oracle for every candidate configuration, and thus generating one sample requires many separate \wfomc{} computations.
\section{Quadratic-Time Sampler for \ctwo{}}
\label{sec:overview}

We first give the sampler assuming its weights are available. The next section computes them.
Throughout this section, we fix a \ctwo{} sentence $\sentence$ in the normal form~\eqref{eq:c2-final-nf} and weights $(\weight,\negweight)$.
All structures and models are defined w.r.t. the signature of $\sentence$.
We assume $n\ge2$; the cases $n\le1$ can be handled by a simple brute-force sampler.

\subsection{Sequential sampling from continuation weights}
\label{subsec:continuation-sampling}

As discussed in the preliminaries, a model is determined by its $n$ 1-types and $\binom{n}{2}$ 2-tables.
Our sampler follows the same sequential sampling order as \oldwms{}, but in a more fine-grained manner.

We fix the sampling order of 1-types and 2-tables as 
\begin{align*}
  &\hattau_1,\ldots,\hattau_n, \hatpi_{n-1\ n},\hatpi_{n-2\ n},\ldots,\hatpi_{1n},\\
  &\hatpi_{n-2\ n-1},\hatpi_{n-3\ n-1},\ldots,\hatpi_{1\ n-1},\ldots,\hatpi_{12}.
\end{align*}
A \emph{sampling prefix} $\partialstruct$ consists of the 1-types and 2-tables
that have been generated according to the fixed sampling order.
We write $\mu\succeq \partialstruct$ if the complete model $\mu$ satisfies every literal fixed by $\partialstruct$.

The \emph{continuation weight} of $\partialstruct$ is
\begin{equation}\label{eq:continuation-weight}
  Z(\partialstruct)
  :=
  \sum_{\mu\in\fomodels{\sentence}{n}:\,\mu\succeq \partialstruct}
  W(\mu\setminus \partialstruct),
\end{equation}
where $W(\mu\setminus \partialstruct)$ is the product of the weights of the 1-types and 2-tables of $\mu$ that have not yet been fixed by $\partialstruct$.
In particular, $Z(\emptyset) = \symwfomc(\sentence,n,\weight,\negweight)$.

Let $\mathcal N(\partialstruct)$ be the set of possible choices for the next sampling step; if the next choice is the 1-type of element $i$, then $\mathcal N(\partialstruct)=\realtypes$; if the next choice is the 2-table between $i$ and $j$, then $\mathcal N(\partialstruct)=\Pi_{\hattau_i\hattau_j}$.
For $a\in\mathcal N(\partialstruct)$, let $\partialstruct\oplus a$ denote the prefix obtained
by appending $a$.
The continuation weights satisfy 
\begin{equation}\label{eq:continuation-weight-recursion}
  Z(\partialstruct) = \sum_{a\in\mathcal N(\partialstruct)} W(a)Z(\partialstruct\oplus a).
\end{equation}
Consequently, the next choice is sampled according to
\begin{equation}
  \Pr(a\mid \partialstruct)
  =
  \frac{W(a)Z(\partialstruct\oplus a)}{Z(\partialstruct)},
  \label{eq:continuation-sampling-prob}
\end{equation}
which forms the basis of our sequential sampling algorithm.

\begin{example}\label{ex:facility-location-sampling}
Consider the instance of \cref{ex:facility-location} with $(n,m,k,h)=(9,3,2,4)$.
Fix the 1-types of the six clients and three facilities. Let the first 2-table concern client $c$ and facility $f$.
Each client omits one facility and each facility is omitted twice, giving $6!/(2!2!2!)=90$ completions.
The atom $S(f,c)$ is forced to be false by \cref{eq:facility-location-served}, so the two candidate 2-tables for $(c,f)$ are $\pi_3$ and $\pi_4$ in \cref{ex:facility-location-types}.
If $\pi_4$ is selected, then $c$ omits $f$; among the other five clients, we choose one more to omit $f$ and two of the remaining four to omit a fixed second facility, giving $5\binom{4}{2}=30$ valid completions.
If $\pi_3$ is selected, then $c$ omits one of the other two facilities; after choosing which one, we choose two of the remaining clients to omit $f$ and one to join $c$ in omitting its chosen facility, giving $2\binom{5}{2}\binom{3}{1}=60$ valid completions.
Under uniform weights, these counts are the two continuation weights, and thus \cref{eq:continuation-sampling-prob} gives $\Pr(\pi_3\mid\partialstruct)=60/(30+60)=2/3$.
\end{example}

The procedure above assumes access to $Z(\partialstruct)$ for the current sampling prefix. Explicitly storing this value for every prefix is
infeasible, since there are exponentially many prefixes.
Our key observation is that $Z(\partialstruct)$ depends on $\partialstruct$ only through a compact lifted summary $\kappa(\partialstruct)$ due to the symmetry among elements in the domain.

\subsection{Lifting sampling prefixes to state configurations}
\label{subsec:lifted-summary}

The 1-types contained in $\partialstruct$ can be summarized by the number of appearances of each 1-type, which is exactly the 1-type configuration used by \oldwms{}.
However, the 2-tables in $\partialstruct$ cannot be summarized in the same way, since they are not symmetric: the 2-table between $i$ and $j$ is not interchangeable with the 2-table between $i$ and $k$.
To this end, we introduce the notion of \emph{residual counting states} to capture their effect on the remaining sampling steps.

\paragraph{Residual counting states.}

For ease of exposition, we view $\partialstruct$ as a set of ground literals that have been fixed in the prefix.
That is, if the 1-type of element $e$ is fixed to $\hattau_e$, then $\partialstruct$ contains all literals in $\hattau_e(e)$; if the 2-table between $e$ and $u$ is fixed to $\hatpi_{eu}$, then $\partialstruct$ contains all literals in $\hatpi_{eu}(e,u)$.

Recall the normal form~\eqref{eq:c2-final-nf} of the sentence $\sentence$.
We say that an element $u$ is a $R_\ell$-\emph{witness} of $e$ in $\partialstruct$ for the $\ell$-th conjunct if $R_\ell(e,u)$ is true in $\partialstruct$.
For each $\ell\in[m]$, let $d_{\partialstruct,\ell}(e)$ be
the number of $R_\ell$-witnesses of $e$ in $\partialstruct$.
The count $d_{\partialstruct,\ell}(e)$ might come from: $R_\ell(e,e)$ if the 1-type of $e$ has been fixed, or $R_\ell(e,u)$ if either the 2-table between $e < u$ or the 2-table between $u < e$ has been fixed in $\partialstruct$.

Suppose that the 1-type of $e$ has been fixed to $\hattau_e$ in $\partialstruct$.
The \emph{residual counting state} $\vecc_{\partialstruct}(e)$ of $e$ is defined as a vector of length $m$, where the $\ell$-th coordinate is
\begin{equation}
  \vecc_{\partialstruct}(e)[\ell]
  :=
  \begin{cases}
    r_\ell-d_{\partialstruct,\ell}(e),
    &
    \begin{array}{l}
    A_\ell(x)\in\hattau_e\text{ and}\\
    d_{\partialstruct,\ell}(e)\leq r_\ell,
    \end{array}
    \\[3mm]
    \overline{r_\ell-d_{\partialstruct,\ell}(e)},
    &
    \begin{array}{l}
    \neg A_\ell(x)\in\hattau_e\text{ and}\\
    d_{\partialstruct,\ell}(e)\leq r_\ell,
    \end{array}
    \\[3mm]
    \top,
    &
    \begin{array}{l}
    \neg A_\ell(x)\in\hattau_e\text{ and}\\
    d_{\partialstruct,\ell}(e)>r_\ell,
    \end{array}
    \\[3mm]
    \bot,
    &
    \begin{array}{l}
    A_\ell(x)\in\hattau_e\text{ and}\\
    d_{\partialstruct,\ell}(e)>r_\ell,
    \end{array}
  \end{cases}
  \label{eq:residual-counting-state}
\end{equation}
Here, $r_\ell - d_{\partialstruct,\ell}(e)$ is the number of additional $R_\ell$-witnesses that $e$ still requires; $\overline{r_\ell - d_{\partialstruct,\ell}(e)}$ means that $e$ must avoid exactly $r_\ell - d_{\partialstruct,\ell}(e)$ additional $R_\ell$-witnesses; and $\top$ and $\bot$ are special symbols that indicate whether the $\ell$-th conjunct has already been satisfied or violated, respectively.
The \emph{state} of $e$ under $\partialstruct$ is defined as
\begin{equation}
  s_{\partialstruct}(e)
  :=
  \bigl(
    \hattau_e,
    \vecc_{\partialstruct}(e)
  \bigr).
  \label{eq:element-state}
\end{equation}
In the concrete instance of \cref{ex:facility-location-sampling}, suppose that a client $c$ and a facility $f$ initially have states $s(c)=(\tau_C,(2,\bar4))$ and $s(f)=(\tau_F,(\bar2,4))$, respectively.
Selecting a 2-table containing $S(c,f)$ changes these states to $(\tau_C,(1,\bar4))$ and $(\tau_F,(\bar2,3))$: the client needs one more facility and the facility needs three more clients.

Let $\mathcal S$ be the space of all possible states.
For a set of elements $D\subseteq [n]$, its \emph{state configuration under $\partialstruct$} is the non-negative integer vector $\vecK_{\partialstruct,D}$ indexed by $\mathcal S$, where
\begin{equation}
  \vecK_{\partialstruct,D}[s]
  :=
  \bigl|
    \{e\in D:s_{\partialstruct}(e)=s\}
  \bigr|.
  \label{eq:state-configuration}
\end{equation}

\paragraph{Lifted summaries.}
We first isolate prefixes whose inconsistency can be detected directly from the current sampling prefix.
A sampling prefix $\partialstruct$ is called \emph{invalid} if one of the following conditions holds:
\begin{enumerate}
  \item $\partialstruct$ contains all 1-types, but the unary literals in the 1-types violate a unary counting constraint $\exists^{\diamond u_i}x:U_i(x)$ in \cref{eq:c2-final-nf},
  \item there exists an element whose residual counting state contains $\bot$, or
  \item all 2-tables incident to an element have been sampled, but there is a residual counting coordinate that is not in $\{0, \bar 1,\ldots,\bar r_\ell,\top\}$ for some $\ell$-th conjunct.
\end{enumerate}
Every invalid prefix has no valid completion and hence has continuation
weight zero.
For all invalid prefixes $\partialstruct$, we use a special symbol $\kappa(\partialstruct)=\mathsf{invalid}$ to denote its lifted summary with $\widehat Z(\mathsf{invalid})=0$.
For instance, assigning a third facility to a client in \cref{ex:facility-location-sampling} yields $\mathsf{invalid}$.

For valid prefixes, we define the lifted summary $\kappa(\partialstruct)$ to be a tuple that contains the information needed to compute the continuation weight $Z(\partialstruct)$.

Suppose that $\partialstruct$ contains the first $i$ sampled 1-types $\hattau_1,\ldots,\hattau_i$ and no 2-tables, so that the next choice is $\hattau_{i+1}$. The lifted summary of
$\partialstruct$ is
\begin{equation}
  \kappa(\partialstruct)
  :=
  \bigl(
    \mathsf{type},
    i,
    \vecK_{\partialstruct,[i]}
  \bigr).
  \label{eq:type-prefix-summary}
\end{equation}

Now suppose that all 1-types have been sampled and that the next choice is $\hatpi_{ij}$, where $1\leq i<j\leq n$.
We call $j$ the \emph{pivot}. The elements in $[i]$ are \emph{pending}, since their 2-tables with the pivot have not yet
been sampled. The elements in $\{i+1,\ldots,j-1\}$ are \emph{processed}, since their 2-tables with the pivot have already been sampled.
With $f$ as pivot, choosing $S(c,f)$ moves $c$ from pending to processed. The lifted summary is
\begin{equation}
  \kappa(\partialstruct)
  :=
  \bigl(
    \mathsf{table},
    i,
    j,
    s_{\partialstruct}(j),
    \vecK_{\partialstruct,[i]},
    \vecK_{\partialstruct,\{i+1,\ldots,j-1\}}
  \bigr).
  \label{eq:table-prefix-summary}
\end{equation}
Elements $e>j$ are omitted from the summary, since 1-types and 2-tables incident to such elements have already been fixed.
Consequently, they participate in no remaining sampling decision; their previously contributed weights are excluded from $Z(\partialstruct)$, and their effects on the active elements $1,\ldots,j$ are already recorded in the residual states of those elements.
For a valid prefix $\partialstruct$ containing all $n$ 1-types and all
$\binom{n}{2}$ 2-tables, we set
$\kappa(\partialstruct)=\mathsf{model}$ and
$\widehat Z(\mathsf{model})=1$; such a prefix is a model of
$\sentence$.

Then, we have the following lemma, whose proof is given in the appendix.
Intuitively, once the weights of previous choices in the prefix are factored out, the concrete identities of elements are irrelevant. 
Only their roles in the current sampling step and their residual counting states affect the remaining problem.

\begin{lemma}[Summary sufficiency]
  \label[lemma]{lem:summary-sufficiency}
Let $\partialstruct$ and $\partialstruct'$ be two sampling prefixes at the same sampling stage. If $\kappa(\partialstruct) = \kappa(\partialstruct')$,
then $Z(\partialstruct) = Z(\partialstruct')$.
\end{lemma}

By \cref{lem:summary-sufficiency}, we can define the lifted continuation weight $\widehat Z(\xi) := Z(\partialstruct)$ for any $\partialstruct$ such that $\kappa(\partialstruct)=\xi$.
Consequently, $Z(\partialstruct) = \widehat Z\bigl(\kappa(\partialstruct)\bigr)$.

\subsection{Sampling algorithm}
\label{subsec:sampling-algorithm}

\begin{algorithm}[t]
\caption{\ourSampler{}}
\label{alg:continuation-sampler}
\DontPrintSemicolon
\KwIn{$\sentence$, $n$, $\weight$, $\negweight$}
\KwOut{A model $\mu\models\sentence$ over $[n]$}

$\widehat Z
  \gets
  \textsc{Preprocess}(\sentence,n,\weight,\negweight)$\;

$\partialstruct\gets\emptyset$; $\xi\gets(\mathsf{type},0,\mathbf 0)$\;

\For{$i\gets1,\ldots,n$}{
  Sample $\hattau_i=\tau$ over $\realtypes$ with probability proportional to $W(\tau)\cdot \widehat Z(\operatorname{upd}_1(\partialstruct,\xi,\tau))$\;

  $\xi\gets\operatorname{upd}_1(\partialstruct,\xi,\hattau_i)$;
  $\partialstruct
    \gets
    \partialstruct\oplus\hattau_i$\;
}
\BlankLine
\For{$j\gets n,n-1,\ldots,2$}{
  \For{$i\gets j-1,j-2,\ldots,1$}{
    Sample $\hatpi_{ij}=\pi$ over $\Pi_{\hattau_i\hattau_j}$ with probability proportional to $W(\pi)\cdot \widehat{Z}(\operatorname{upd}_2(\partialstruct,\xi,\pi))$\;
 
    $\xi\gets\operatorname{upd}_2(\partialstruct, \xi,\hatpi_{ij})$;
    $\partialstruct
      \gets
      \partialstruct\oplus\hatpi_{ij}$\;
  }
}

\KwRet{} the unique model determined by $\partialstruct$\;
\end{algorithm}

In \cref{alg:continuation-sampler}, \textsc{Preprocess} supplies the lifted continuation weights for \ourSampler{}.
The sampler maintains the sampling prefix $\partialstruct$ and the lifted summary $\xi=\kappa(\partialstruct)$.
We write $\operatorname{upd}_1(\partialstruct,\xi,\tau)$ and $\operatorname{upd}_2(\partialstruct,\xi,\pi)$ for the updated lifted summary after appending a 1-type or 2-table to $\partialstruct$, respectively.

During the 1-type stage, $\operatorname{upd}_1$ inserts the initial state
of the new element into the state configuration.  After the last
1-type, it also checks the unary counting constraints and changes the summary to the 2-table stage, with element $n$ as the first pivot.
During the 2-table stage, suppose the next pair is $(i,j)$ and the selected table is $\pi$.
Only the endpoint states change: coordinate $\ell$ is decremented for $i$ when $R_\ell(x,y)\in\pi$ and for $j$ when $R_\ell(y,x)\in\pi$, with underflow mapped to $\bot$ and $\bar0$ mapped to $\top$.  If $i>1$, the updated state of $i$ moves from the pending to the processed configuration and $s_j^\pi$ becomes the new pivot state.
If $i=1$, pivot $j$ is complete and is checked; the summary then either becomes $\mathsf{model}$ when $j=2$, or is reinitialized with pivot $j-1$.
Any failed check yields $\mathsf{invalid}$.
The explicit formulas are given in the appendix. Since the sentence is fixed, each update takes $O(1)$ time.
The following theorem establishes the time complexity of the sampling algorithm.

\begin{theorem}
\label{thm:sampling-complexity}
Let $(\sentence,\weight,\negweight,n)$ be a \wfoms{} instance over unary and binary predicates with $n\ge2$ and $\symwfomc(\sentence,n,\weight,\negweight)>0$.
After the lifted continuation weights $\widehat Z(\cdot)$ have been precomputed, \ourSampler{} samples every model $\mu$ of $\sentence$ over $[n]$ with probability
$\typeweight{\mu}/\symwfomc(\sentence,n,\weight,\negweight)$ in $O(n^2)$ time.
\end{theorem}

The bound is worst-case optimal for explicit output: a binary relation has $n^2$ ground entries.

\section{Preprocessing for lifted continuation weights}
\label{sec:preprocessing}

A dynamic program supplies the lifted continuation weights $\widehat Z(\cdot)$ used by the sampler.

Let $N=n+\binom{n}{2}$ be the total number of sampling steps.
We call a lifted summary \emph{regular} if it is neither $\mathsf{invalid}$ nor $\mathsf{model}$.
For $0\le t<N$, let $\mathfrak K_t$ be the set of all regular lifted summaries of sampling prefixes after exactly $t$ choices (either 1-type or 2-table) in the fixed sampling order.

The preprocessing is presented in \cref{alg:preprocess}.
Starting from the empty prefix, construct each layer by enumerating compatible successor summaries, trying each feasible endpoint state in the corresponding histogram.
The boundary values are
$\widehat Z(\mathsf{model})=1$ and
$\widehat Z(\mathsf{invalid})=0$.
For $t=N-1,\ldots,0$, the algorithm computes $\widehat Z(\xi)$ for every $\xi\in\mathfrak K_t$ by enumerating all possible successors $\kappa(\partialstruct_\xi\oplus a)$ for $a\in\mathcal N(\partialstruct_\xi)$ and summing their weighted contributions according to \cref{eq:continuation-weight-recursion}.
By \cref{lem:summary-sufficiency}, we have
\begin{equation}
\label{eq:lifted-continuation-dp}
  \widehat Z(\xi)
  =
  \sum_{a\in\mathcal N(\partialstruct_\xi)}
  W(a)\,
  \widehat Z\bigl(
    \kappa(\partialstruct_\xi\oplus a)
  \bigr),
\end{equation}
where $\partialstruct_\xi$ is an arbitrary prefix with $\kappa(\partialstruct_\xi)=\xi$.
If $t<N-1$, every successor $\kappa(\partialstruct_\xi\oplus a)$ either belongs to $\mathfrak K_{t+1}$ or is $\mathsf{invalid}$; otherwise, when $t=N-1$, every successor is either $\mathsf{model}$ or $\mathsf{invalid}$.
Thus the value of every successor is already available when
$\widehat Z(\xi)$ is computed.
For instance, for the summary immediately before deciding $S(c,f)$ in \cref{ex:facility-location-sampling}, the two successor weights are $60$ and $30$, so the backward recurrence stores $\widehat Z(\xi)=60+30=90$.

\begin{algorithm}[t]
\caption{\textsc{Preprocess}$(\sentence,n,\weight,\negweight)$}
\label{alg:preprocess}
\DontPrintSemicolon
\KwIn{$\sentence$, $n$, $\weight$, $\negweight$}
\KwOut{$\widehat Z(\cdot)$}

Construct $\mathfrak K_0,\ldots,\mathfrak K_{N-1}$ and fix a representative $\partialstruct_\xi$ for every regular summary $\xi$\;

Initialize $\widehat Z(\mathsf{invalid})\gets0$ and
$\widehat Z(\mathsf{model})\gets1$\;

\For{$t\gets N-1,N-2,\ldots,0$}{
  \ForEach{$\xi\in\mathfrak K_t$}{
    $z\gets0$\;

    \ForEach{$a\in\mathcal N(\partialstruct_\xi)$}{
      $\xi'\gets\kappa(\partialstruct_\xi\oplus a)$\;

      $z\gets z+W(a)\cdot\widehat Z(\xi')$\;
    }

    $\widehat Z(\xi)\gets z$\;
  }
}

\KwRet{$\widehat Z$}\;
\end{algorithm}

\begin{proposition}[Correctness of preprocessing]
\label[proposition]{prop:preprocessing-correctness}
Let $\widehat Z$ be the dictionary returned by
\textsc{Preprocess}$(\sentence,n,\weight,\negweight)$.
For every sampling prefix $\partialstruct$, we have $\widehat Z\bigl(\kappa(\partialstruct)\bigr) = Z(\partialstruct)$.
\end{proposition}

\cref{prop:preprocessing-correctness} follows from
\cref{lem:summary-sufficiency} and an induction on the number of
remaining sampling steps; see the appendix for details.
In particular, it applies to every prefix reached by \ourSampler{}.
We can also bound the time and space complexity of \textsc{Preprocess}.
Let $q$ be the number of possible element states.
From~\eqref{eq:residual-counting-state},
$q \le |\realtypes| \prod_{\ell=1}^{m}(2r_\ell+4)$.

\begin{proposition}
\label[proposition]{prop:preprocessing-complexity}
For a fixed sentence $\sentence$, \textsc{Preprocess} runs in $O(n^{2q})$ time and uses $O(n^{2q})$ space.
\end{proposition}

\begin{remark}
Since $Z(\emptyset)=\symwfomc(\sentence,n,\weight,\negweight)$, \cref{alg:preprocess} also provides a lifted \wfomc{} algorithm for \ctwo{}.
The $O(n^{2q})$ bound covers this counting pass with its continuation weights retained. Other lifted counting algorithms use different state parameters~\citep{sun2026fast}.
\end{remark}
\begin{figure*}[t]
  \centering
  \captionsetup[subfigure]{skip=2pt} 

  \begin{subfigure}[t]{0.24\textwidth}
    \includegraphics[width=\linewidth]{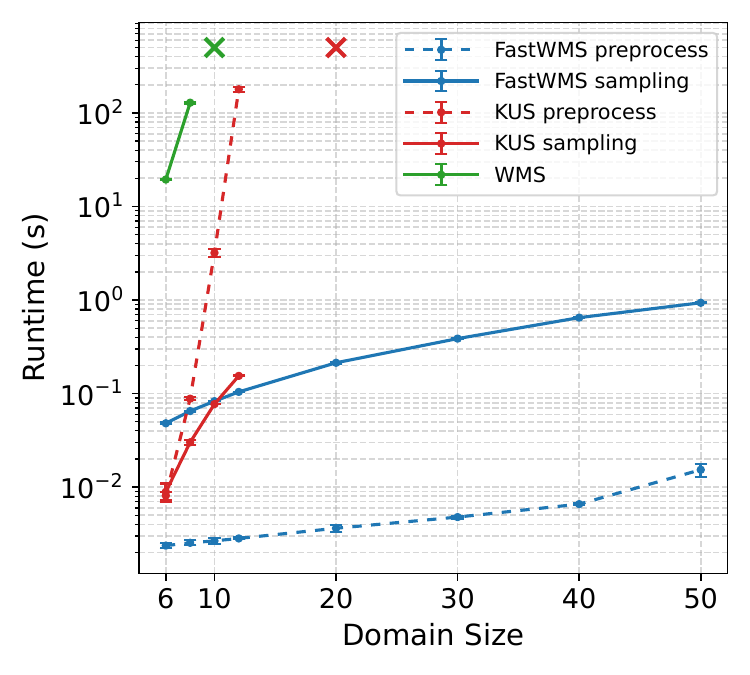}
    \caption{$\Gamma_{\mathrm{2-regular}}$}\label{fig:trg}
  \end{subfigure}
  \begin{subfigure}[t]{0.24\textwidth}
    \includegraphics[width=\linewidth]{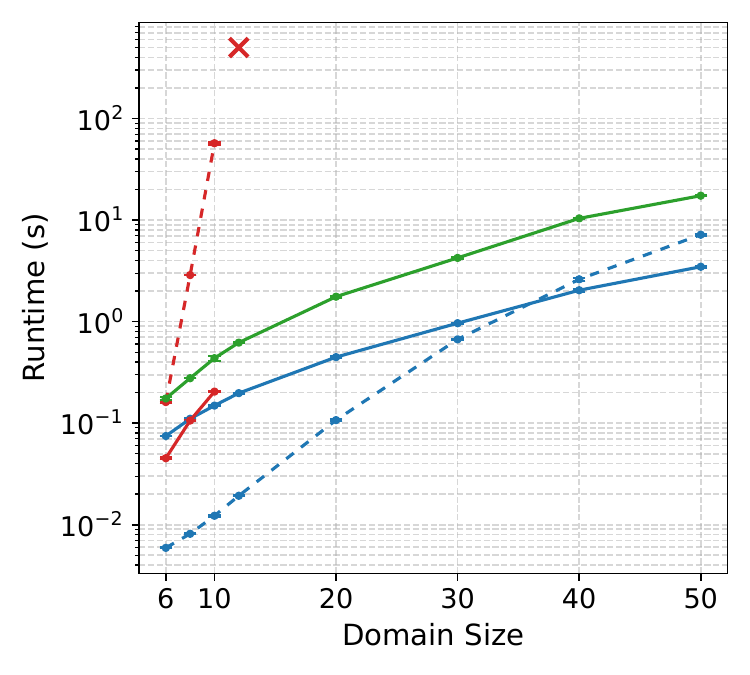}
    \caption{$\Gamma_{\mathrm{4-color}}$}\label{fig:fcg}
  \end{subfigure}
  \begin{subfigure}[t]{0.24\textwidth}
    \includegraphics[width=\linewidth]{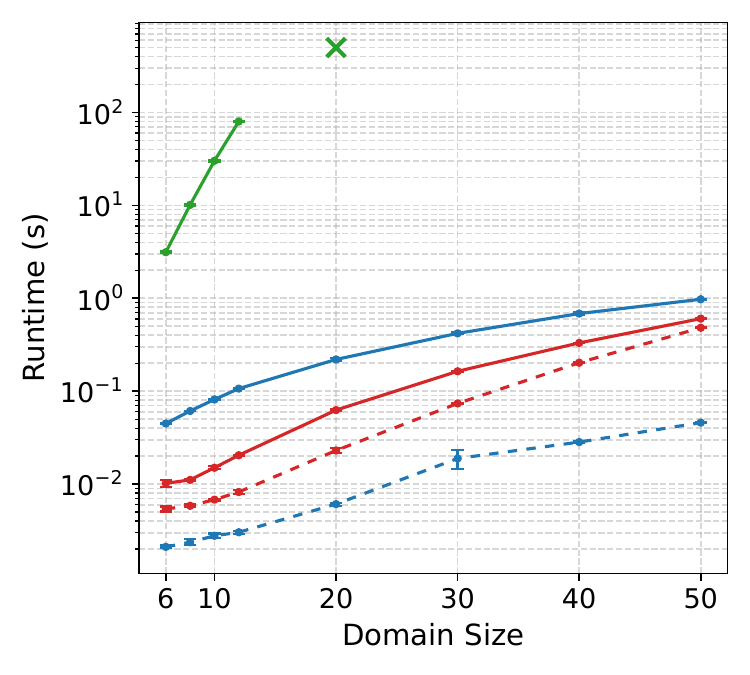}
    \caption{$\Gamma_{\mathrm{function}}$}\label{fig:fnf}
  \end{subfigure}
  \begin{subfigure}[t]{0.24\textwidth}
    \includegraphics[width=\linewidth]{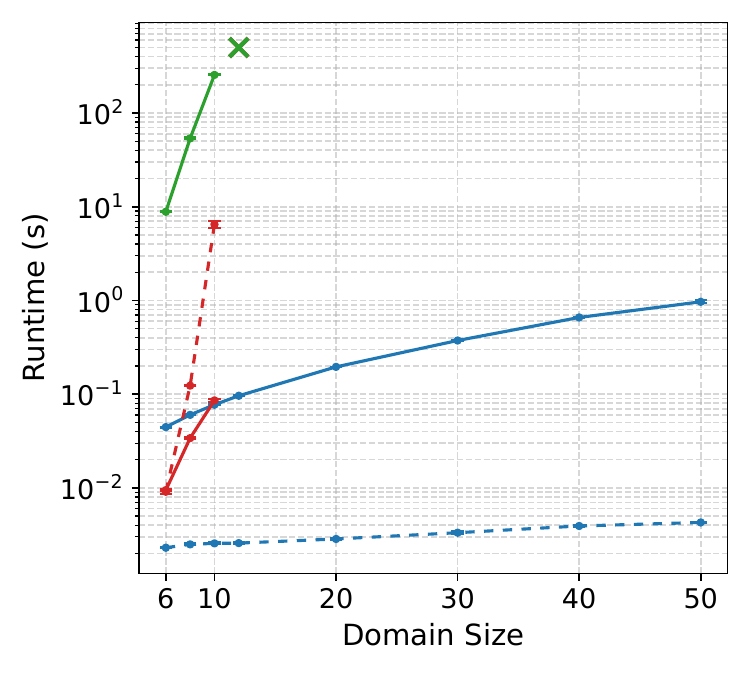}
    \caption{$\Gamma_{\mathrm{permutation}}$}\label{fig:pnf}
  \end{subfigure}

  \vspace{1ex} 

  \begin{subfigure}[t]{0.24\textwidth}
    \includegraphics[width=\linewidth]{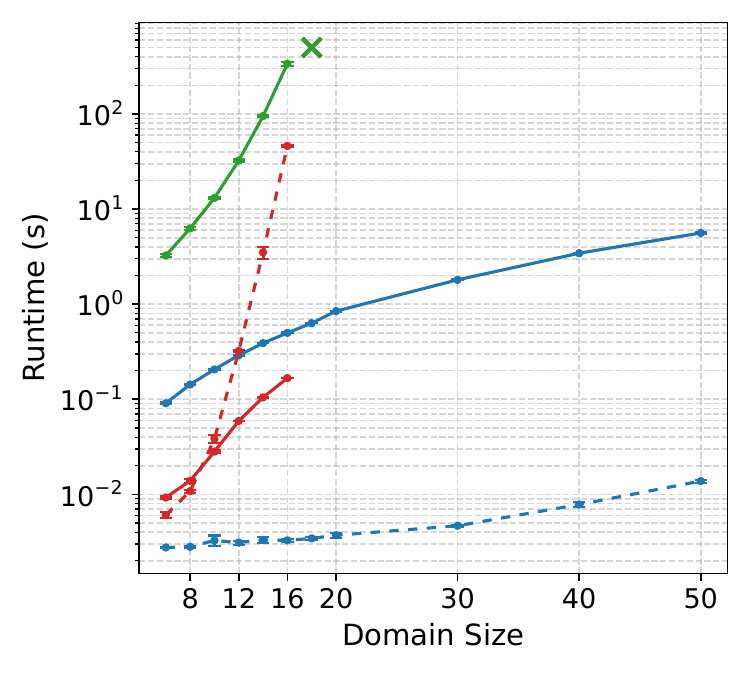}
    \caption{$\Psi_{\mathrm{deskmate}}$}\label{fig:dm}
  \end{subfigure}
  \begin{subfigure}[t]{0.24\textwidth}
    \includegraphics[width=\linewidth]{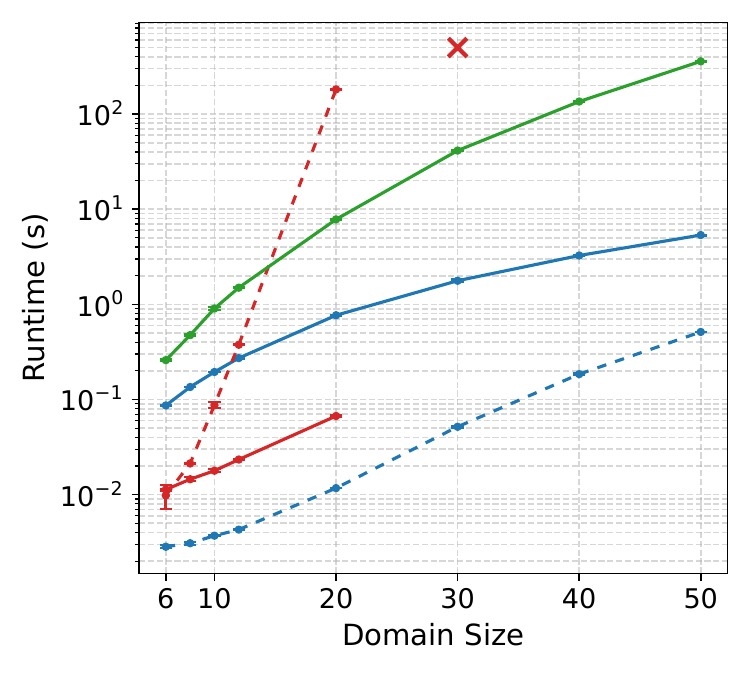}
    \caption{$\Psi_{\mathrm{friend-smoke}}$}\label{fig:fs}
  \end{subfigure}
  \begin{subfigure}[t]{0.24\textwidth}
    \includegraphics[width=\linewidth]{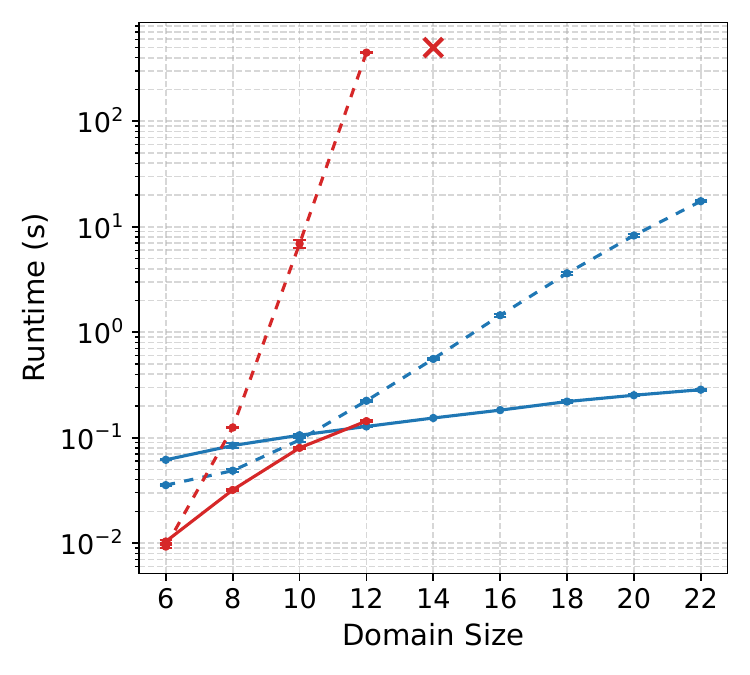}
    \caption{$\Gamma_{\mathrm{fac}}$ ($m=n/2$, $k=h=2$)}\label{fig:fl}
  \end{subfigure}

  \vspace{1ex}

  \begin{subfigure}[t]{0.24\textwidth}
    \includegraphics[width=\linewidth]{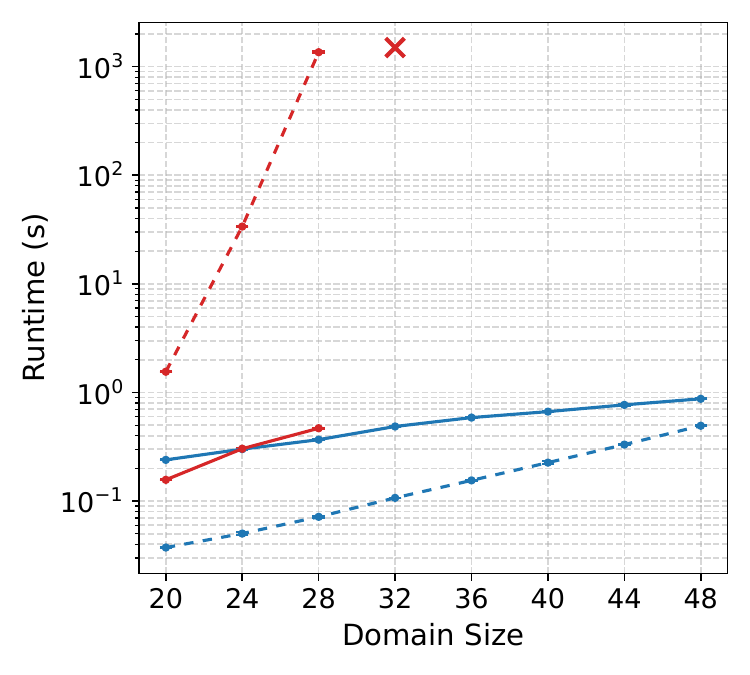}
    \caption{$\Gamma_{\mathrm{stm}}$ (4 types)}\label{fig:stm4}
  \end{subfigure}
  \begin{subfigure}[t]{0.24\textwidth}
    \includegraphics[width=\linewidth]{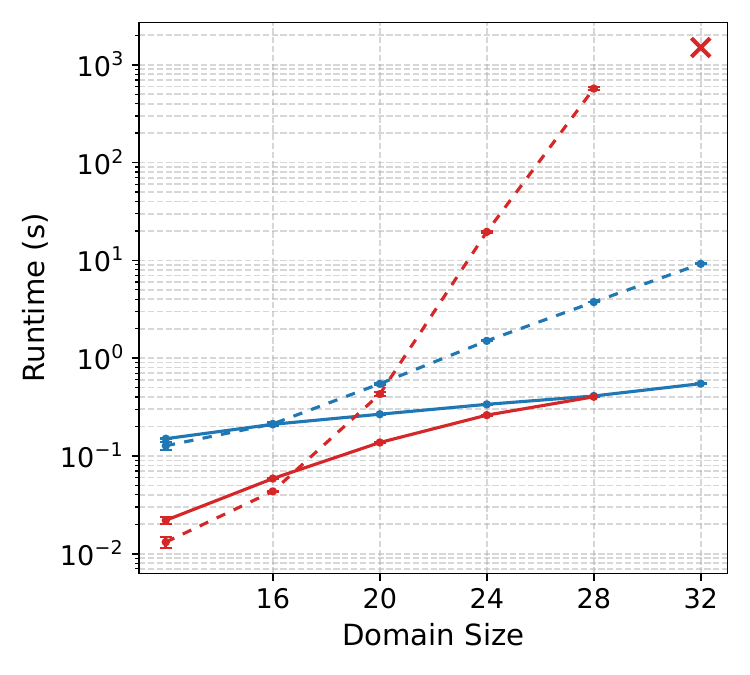}
    \caption{$\Gamma_{\mathrm{stm}}$ (5 types)}\label{fig:stm5}
  \end{subfigure}
  \begin{subfigure}[t]{0.24\textwidth}
    \includegraphics[width=\linewidth]{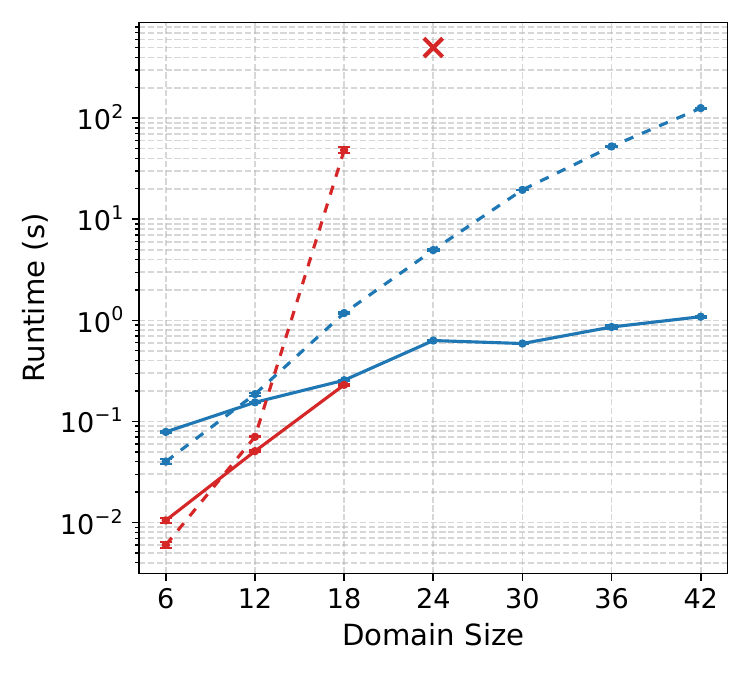}
    \caption{$\Gamma_{\mathrm{str}}$ (3 types)}\label{fig:str3}
  \end{subfigure}
  \begin{subfigure}[t]{0.24\textwidth}
    \includegraphics[width=\linewidth]{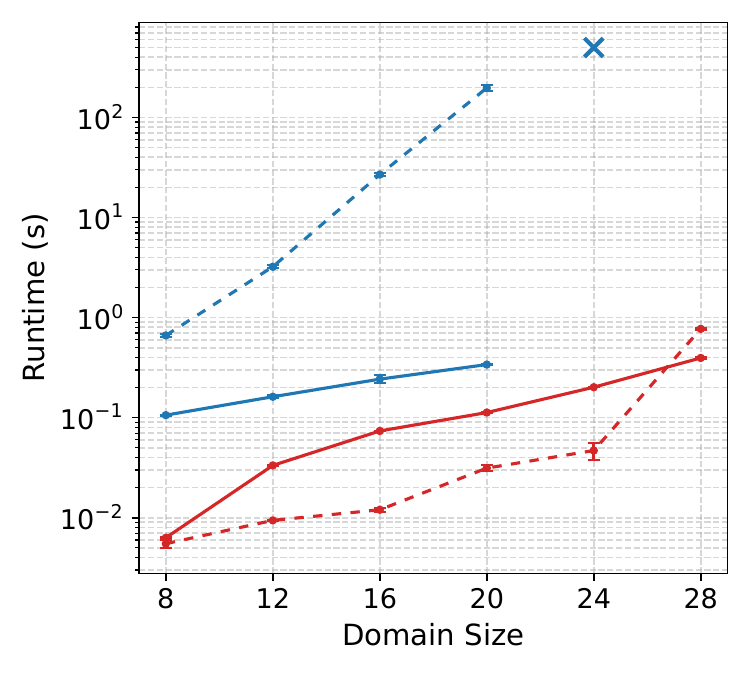}
    \caption{$\Gamma_{\mathrm{str}}$ (4 types)}\label{fig:str4}
  \end{subfigure}
  \caption{Performance comparison of \ourSampler{} against \oldwms{} and KUS. Preprocessing and Sampling 1,000 models.}
  \label{fig:experiments}
\end{figure*}

\section{Experiments}
\label{sec:experiments}

We implement \ourSampler{} in Python using the alias method for discrete sampling.\footnote{\url{https://github.com/lucienwang1009/lifted_sampling_c2}}
We benchmark against \oldwms{}\footnote{\url{https://github.com/lucienwang1009/lifted_sampling_fo2}}  \citep{wang2024lifted} and KUS\footnote{\url{https://github.com/meelgroup/KUS}}  \citep{sharma2018knowledge}. 
We generate 1,000 samples per instance with a 500\,s time limit (1,500\,s for Stable Marriage).
We report mean runtimes over five runs to account for variability in sampling time.


\paragraph{\ctwo{} sampling.} 

We use benchmarks from \citet{wang2024lifted} and additional sentences their sampler could not handle. The appendix gives the formulas.

(i) Combinatorial generation problems: \textsc{2-regular graphs}, \textsc{4-colored graphs}, \textsc{function-no-fix} and \textsc{permutation-no-fix}.

(ii) Markov logic networks with counting formulas reduced to \wfoms{}: \textsc{deskmate}, \textsc{friends-smokers}.

(iii) $\mathrm{C}^2$ sentences with a global cardinality constraint as shown in \cref{ex:facility-location}: \textsc{facility-location problem}.

Including preprocessing, \ourSampler{} is faster than \oldwms{} on all 31 comparable instances in \cref{fig:experiments}. The speedup is roughly three orders of magnitude on \textsc{permutation-no-fix} at $n=10$. While \oldwms{} requires repeatedly invoking the \wfomc{} oracle during sampling, \ourSampler{} reuses the continuation weights from preprocessing.
\oldwms{} fails to run the facility-location problem even on small domain sizes.

Compared with KUS, \ourSampler{} reaches larger domains on most families. The missing KUS points are d-DNNF compilation timeouts.

\paragraph{Stable matching/roommates problem.} 

With bounded agent types, both problems admit $\mathrm{C}^2$ encodings~\citep{kuula2026first}.

The \textsc{Stable Marriage Problem} $\Gamma_{\mathrm{stm}}$ seeks a stable one-to-one matching between two equally sized sets of agents, ensuring that no two agents prefer each other over their assigned partners. Similarly, the \textsc{Stable Roommates Problem} $\Gamma_{\mathrm{str}}$ seeks a stable pairing within a single pool of an even number of agents under the same stability condition. The benchmark includes Stable Marriage instances with 4 or 5 agent types (e.g., 3 male types and 2 female types) and Stable Roommates instances with 3 or 4 agent types. All agents of the same type share identical preference orders.
We generate the sentences with the script of \citet{kuula2026first}.

\oldwms{} times out even for one draw on small matching instances, leaving \ourSampler{} and KUS.
\Cref{fig:stm4,fig:stm5,fig:str3,fig:str4} separate batch sampling from preprocessing. KUS draws each model by traversing its compiled circuit.
Compilation limits KUS on most matching families.
The 4-type Stable Roommates benchmark in \cref{fig:str4} is a notable exception: KUS is faster in preprocessing and handles domains up to $n=28$, whereas \ourSampler{} times out at $n=24$.
This exception illustrates that the two methods benefit from different structural properties: lifted preprocessing is generally more scalable across these benchmarks, but knowledge compilation can be substantially more effective when the grounded formula admits a compact compiled representation.

The appendix also reports how runtime varies with batch size and how much memory preprocessing requires.

\section{Conclusion}
\label{sec:conclusion}

We presented \ourSampler{}, an exact lifted sampler for \ctwo{} that samples the 1-types and 2-tables of a model in worst-case-optimal $O(n^2)$ time for a fixed sentence under unit-cost arithmetic, after one lifted counting pass.
Including preprocessing, \ourSampler{} is up to three orders of magnitude faster than \oldwms{} for 1,000 draws and reaches larger domains than KUS on most benchmark families.
We anticipate that \ourSampler{} will serve as a practical and efficient tool for constrained sampling in \ctwo{} domains.
Future directions include extending \ourSampler{}'s applicability to a broader class of logical sentences beyond \ctwo{}, and investigating its integration with other probabilistic reasoning frameworks.

\newpage
\section*{Acknowledgments}
Kuncheng Zou and Yuanhong Wang were supported by the National Natural Science Foundation of China (No.~62506141).
V\'{a}clav K\r{u}la and Ond\v{r}ej Ku\v{z}elka were supported by the Czech Science Foundation, Grant No. GA26-23758S. 
V\'{a}clav K\r{u}la was also supported by the Central Europe Leuven StrategicAlliance (CELSA) project Towards Scalable Algorithms for Neuro-Symbolic AI. 
Yi Chang was supported by the New Cornerstone Science Foundation through the XPLORER PRIZE.
Yuyi Wang was supported by the Science and Technology Innovation Program of Hunan Province (No.2026RC1078).
\bibliography{references}

\clearpage
\twocolumn[\centering{\Large\bfseries Technical Appendix\par}]
\section{Normal Form of \ctwo{} Sentences}
\label{app:normal-form}

We sketch the reduction used in the main text to transform any \ctwo{} sentence into the normal form in~\eqref{eq:c2-final-nf}. The sentence is fixed, so the number of introduced predicates and Boolean cases is independent of the domain size.

First apply a Scott--Tseitin transformation from the inside out. Each quantified subformula with one free variable is replaced by a fresh unary predicate, and a defining equivalence is added. A subformula
\[
  \exists^{=k}y:\varphi(x,y)
\]
is replaced by
$\exists^{=k}y:R(x,y)$
after introducing a fresh binary predicate $R$ together with
\[
  \forall x\forall y:
  \bigl(
    R(x,y)\leftrightarrow\varphi(x,y)
  \bigr).
\]
Fresh predicates receive neutral weights
$\weight(P)=\negweight(P)=1$.
Because the defining equivalences uniquely determine their interpretations, every original model has one weight-preserving expansion.

Local counting comparisons reduce to exact-count indicators. For example, introduce predicates $B_0,\ldots,B_k$ satisfying
\[
  B_j(x)
  \leftrightarrow
  \exists^{=j}y:R(x,y).
\]
Then
\begin{align*}
  \exists^{\le k}y:R(x,y)
  &\equiv
  \bigvee_{j=0}^{k}B_j(x),\\
  \exists^{\ge k}y:R(x,y)
  &\equiv
  \bigwedge_{j=0}^{k-1}\neg B_j(x),\\
  \exists^{\neq k}y:R(x,y)
  &\equiv
  \neg B_k(x).
\end{align*}
The Boolean relationships between the original indicator and the $B_j$ predicates are placed in $\Gamma_{\forall}$. Hence every binary counting conjunct can be written using an exact count
\[
  \forall x:
  \bigl(
    A_\ell(x)
    \leftrightarrow
    \exists^{=r_\ell}y:R_\ell(x,y)
  \bigr).
\]

Global counting constraints can be treated similarly. Exact and nonexact constraints already have the required form. Moreover,
\[
  \exists^{\ge k}x:U(x)
  \equiv
  \bigwedge_{j=0}^{k-1}
  \exists^{\neq j}x:U(x),
\]
whereas
\[
  \exists^{\le k}x:U(x)
  \equiv
  \bigvee_{j=0}^{k}
  \exists^{=j}x:U(x).
\]
The latter disjunction is a disjoint union of at most $k+1$ components. More generally, the finitely many nullary choices introduced by the Scott--Tseitin transformation can be enumerated. This yields a finite disjoint family of normal-form sentences. The weighted model count of the original sentence is the sum of the component counts, and exact sampling is obtained by first selecting a component with probability proportional to its count and then sampling from that component.

\section{Incremental Updates of Lifted Summaries}
\label{app:summary-updates}

We make the two updates from the main text explicit.  For a state
$s=(\tau,\vecc)$, write $\operatorname{bad}(s)$ if some coordinate is
$\bot$, and write $\operatorname{fine}(s)$ if
\[
  \vecc[\ell]\in\{0,\bar1,\ldots,\bar r_\ell,\top\}
  \quad\text{for every }\ell\in[m].
\]
Thus $\operatorname{fine}(s)$ is precisely the condition for an element with no remaining incident 2-table to satisfy all binary counting
conjuncts.  
For a configuration $\vecK$, let $\operatorname{unaryOK}(\vecK)$ mean that
\[
  \sum_{s:\,U_p(x)\in\operatorname{type}(s)}\vecK[s]
  \ \diamond\ u_p
\]
holds for every unary conjunct
$\exists^{\diamond u_p}x:U_p(x)$ in~\eqref{eq:c2-final-nf}.

When a new witness is added, residual coordinate $\ell$ is updated by
\begin{equation}
\label{eq:residual-coordinate-update}
\begin{aligned}
  k&\mapsto k-1,&
  0&\mapsto\bot,&
  \bar k&\mapsto\overline{k-1},\\
  \bar0&\mapsto\top,&
  \top&\mapsto\top,&
  \bot&\mapsto\bot,
\end{aligned}
\end{equation}
where $1\le k\le r_\ell$; without a new witness the coordinate is
unchanged.  Given a table $\pi(x,y)$, let $s_i^\pi$ and $s_j^\pi$ be
the states obtained from $s_{\partialstruct}(i)$ and
$s_{\partialstruct}(j)$ by applying
\eqref{eq:residual-coordinate-update} in coordinate $\ell$ exactly
when $R_\ell(x,y)\in\pi$ and $R_\ell(y,x)\in\pi$, respectively.

\paragraph{1-type update.}
Let $\xi=(\mathsf{type},i,\vecK)$ and let $s_\tau$ be the state obtained
from~\eqref{eq:residual-counting-state} with fixed witness count
$\indicator{R_\ell(x,x)\in\tau}$ in coordinate $\ell$.  With
$\vecK'=\vecK+\unittensor_{s_\tau}$, the successor is
$\mathsf{invalid}$ if $\operatorname{bad}(s_\tau)$, or if $i+1=n$
and $\operatorname{unaryOK}(\vecK')$ fails.  Otherwise,
\begin{align*}
&\operatorname{upd}_1(\partialstruct,\xi,\tau)\\
&\quad =
\begin{cases}
  (\mathsf{type},i+1,\vecK'),&i+1<n,\\
  (\mathsf{table},n-1,n,s_\tau,\vecK,\mathbf0),&i+1=n.
\end{cases}
\end{align*}
In the last case, element $n$ is the first pivot, $\vecK$ represents
the pending elements $[n-1]$, and the processed configuration is
empty.

\paragraph{2-table update.}
Let
\[
  \xi=(\mathsf{table},i,j,s_j,
       \vecK^{\mathsf{pen}},\vecK^{\mathsf{pro}}),
\]
where $\vecK^{\mathsf{pen}}$ and $\vecK^{\mathsf{pro}}$ are the pending and processed configurations, respectively, and abbreviate $s_i:=s_{\partialstruct}(i)$.  If
\[
  \operatorname{bad}(s_i^\pi)\lor\operatorname{bad}(s_j^\pi),
\]
the successor is $\mathsf{invalid}$.
Assume below that neither state is bad.

If $i>1$, element $i$ moves from the pending to the processed
configuration:
\begin{align*}
&\operatorname{upd}_2(\partialstruct,\xi,\pi) = \\
&\quad (\mathsf{table},i-1,j,s_j^\pi,
 \vecK^{\mathsf{pen}}-\unittensor_{s_i},
 \vecK^{\mathsf{pro}}+\unittensor_{s_i^\pi}).
\end{align*}

Now let $i=1$.  The pivot $j$ has no remaining incident table, so the
successor is $\mathsf{invalid}$ unless
$\operatorname{fine}(s_j^\pi)$.  Assuming this condition, if $j=2$
then both elements are complete and
\begin{align*}
\operatorname{upd}_2(\partialstruct,\xi,\pi)
=
\begin{cases}
  \mathsf{model},&\operatorname{fine}(s_i^\pi),\\
  \mathsf{invalid},&\text{otherwise}.
\end{cases}
\end{align*}
If $j>2$, define
\[
  \vecK^{\mathsf{rem}}
  :=\vecK^{\mathsf{pro}}+\unittensor_{s_i^\pi},
  \qquad
  s^\star:=s_{\partialstruct\oplus\pi}(j-1).
\]
The next pivot is $j-1$, all elements in $[j-2]$ are pending, and
\begin{align*}
\operatorname{upd}_2(\partialstruct,\xi,\pi) =
(\mathsf{table},j-2,j-1,s^\star,
 \vecK^{\mathsf{rem}}-\unittensor_{s^\star},\mathbf0).
\end{align*}

The invalidity guards and the three transitions above are exhaustive.
They follow directly from the state definition and the pending/processed partition in \eqref{eq:table-prefix-summary}; hence each returned value is $\kappa(\partialstruct\oplus\tau)$ or $\kappa(\partialstruct\oplus\pi)$, respectively. 
An implementation stores the current state of each active element together with the two configurations.
Since the number of coordinates and the configuration dimension depend only on the fixed sentence, every update takes $O(1)$ time in the unit-cost arithmetic RAM model.

\section{Omitted Proofs}

\begin{proof}[Proof of \cref{lem:summary-sufficiency}]
If the common summary is $\mathsf{invalid}$, then neither prefix has a
valid continuation, and hence
\[
  Z(\partialstruct)=Z(\partialstruct')=0.
\]
The same argument applies if the common summary is $\mathsf{model}$, in which case both prefixes are complete valid models and have one empty continuation.
Below we consider the case of other summaries.

For a sampling prefix $\partialstruct$, let
$\operatorname{Rem}(\partialstruct)$ be the set of complete assignments
to all 1-types and 2-tables that have not yet been fixed by
$\partialstruct$, and define
\[
  \operatorname{Cont}(\partialstruct)
  :=
  \left\{
    \eta\in\operatorname{Rem}(\partialstruct):
    \partialstruct\cup\eta\in\fomodels{\sentence}{n}
  \right\}.
\]
By the definition of continuation weight,
\[
  Z(\partialstruct)
  =
  \sum_{\eta\in\operatorname{Cont}(\partialstruct)}W(\eta).
\]
We construct a bijection
\[
  \Phi:
  \operatorname{Rem}(\partialstruct)
  \longrightarrow
  \operatorname{Rem}(\partialstruct')
\]
that preserves both validity and remaining weight. It then restricts
to a weight-preserving bijection between the two continuation sets.

\paragraph{The 1-type stage.}
Suppose that two prefixes $\partialstruct$ and $\partialstruct'$ have the same lifted summary.
For each state $s\in\mathcal S$, equality of the two state
configurations gives
\[
  \bigl|
    \{e\in[i]:s_{\partialstruct}(e)=s\}
  \bigr|
  =
  \bigl|
    \{e\in[i]:s_{\partialstruct'}(e)=s\}
  \bigr|.
\]
Choose a bijection between these two sets for every $s$. Their union is
a state-preserving bijection on the already typed elements $[i]$.
Extend it arbitrarily to a permutation $\varphi$ of $[n]$ by mapping
the untyped elements $\{i+1,\ldots,n\}$ among themselves.

For $\eta\in\operatorname{Rem}(\partialstruct)$, define
$\Phi(\eta)$ by relabeling every remaining 1-type and 2-table choice
according to $\varphi$. For a pair whose endpoint order is reversed by
$\varphi$, use the transposed 2-table. Since the state contains the
1-type, $\varphi$ maps every fixed 1-type in $\partialstruct$ to the
same fixed 1-type in $\partialstruct'$. Consequently,
$\partialstruct'\cup\Phi(\eta)$ is exactly the relabeling of
$\partialstruct\cup\eta$ by $\varphi$. 
Satisfaction is
invariant under domain permutations, so
\[
  \partialstruct\cup\eta\in\fomodels{\sentence}{n}
  \quad\Longleftrightarrow\quad
  \partialstruct'\cup\Phi(\eta)
  \in\fomodels{\sentence}{n}.
\]
The inverse map is obtained from $\varphi^{-1}$.

\paragraph{The 2-table stage.}
Suppose that the next pair is $(i,j)$ and that the two prefixes have the same lifted summary. 
Equality of the pending configurations gives a state-preserving
bijection
\[
  \varphi_{\mathsf{pen}}:[i]\longrightarrow[i],
\]
and equality of the processed configurations gives a state-preserving
bijection
\[
  \varphi_{\mathsf{pro}}:
  \{i+1,\ldots,j-1\}
  \longrightarrow
  \{i+1,\ldots,j-1\}.
\]
Map the pivot $j$ to itself. These maps combine into a bijection
$\varphi:[j]\to[j]$ that preserves the state and the role of every
active element.

Under the fixed sampling order, the pairs whose 2-tables are still
unassigned are exactly
\[
  \mathcal U_{i,j}
  :=
  \bigl\{\{a,b\}:1\le a<b<j\bigr\}
  \cup
  \bigl\{\{a,j\}:a\in[i]\bigr\}.
\]
Since $\varphi$ maps $[j-1]$ to itself, maps $[i]$ to itself, and
fixes $j$, the map
\[
  \{a,b\}\longmapsto\{\varphi(a),\varphi(b)\}
\]
is a bijection from $\mathcal U_{i,j}$ to itself. Define
$\Phi(\eta)$ by copying the 2-table assigned by $\eta$ to each
unassigned pair onto its image pair, using the transpose whenever the
canonical endpoint order is reversed. This construction is invertible.

We verify that this map preserves satisfaction of every conjunct of
$\sentence$.

For the universal conjunct $\sentence_{\forall}$, every table already
fixed in either regular prefix is realizable. On an unassigned pair,
corresponding endpoints have the same 1-types and receive the same
2-table up to transposition. Hence realizability of that pair is
preserved.

Now fix the $\ell$-th binary counting conjunct and an active element
$e\in[j]$. Let $a_{\eta,\ell}(e)$ be the number of additional
$R_\ell$-witnesses of $e$ contributed by the unassigned pairs under
$\eta$. By construction of $\Phi$,
\[
  a_{\eta,\ell}(e)
  =
  a_{\Phi(\eta),\ell}(\varphi(e)).
\]
Since $\varphi$ is state preserving,
\[
  \vecc_{\partialstruct}(e)[\ell]
  =
  \vecc_{\partialstruct'}(\varphi(e))[\ell].
\]
The residual coordinate records exactly which additional witness
counts are accepted: a value $k$ requires exactly $k$ additional
witnesses, $\bar k$ forbids exactly $k$ additional witnesses, and
$\top$ accepts every additional count. Therefore $e$ satisfies the
$\ell$-th counting conjunct after applying $\eta$ if and only if
$\varphi(e)$ satisfies it after applying $\Phi(\eta)$.

Every element greater than $j$ has no remaining incident 2-table. Its
terminal residual conditions were checked before it was removed from
the active problem, and its contribution to the fixed witness counts
of the active elements is already encoded in their residual states.
Thus completed elements impose no additional condition on the
continuation. The unary cardinality constraints are also unaffected:
all 1-types have already been fixed, and a regular table-stage prefix
has passed the unary checks. Hence
\[
  \partialstruct\cup\eta\in\fomodels{\sentence}{n}
  \quad\Longleftrightarrow\quad
  \partialstruct'\cup\Phi(\eta)
  \in\fomodels{\sentence}{n}.
\]

\paragraph{Weight preservation.}
In either stage, $\eta$ and $\Phi(\eta)$ contain the same multiset of
remaining unary and binary ground literals. 
Thus $W(\eta)=W(\Phi(\eta))$.
Consequently, $\Phi$ restricts to a weight-preserving bijection between
$\operatorname{Cont}(\partialstruct)$ and
$\operatorname{Cont}(\partialstruct')$, and therefore
\[
\begin{aligned}
  Z(\partialstruct)
  =
  \sum_{\eta\in\operatorname{Cont}(\partialstruct)}W(\eta)
  =
  \sum_{\eta'\in\operatorname{Cont}(\partialstruct')}W(\eta')
  =
  Z(\partialstruct'),
\end{aligned}
\]
completing the proof.
\end{proof}

\begin{proof}[Proof of \cref{thm:sampling-complexity}]
For every sampling prefix $\partialstruct$, \cref{eq:continuation-weight-recursion} combined with \cref{lem:summary-sufficiency} gives
$$\sum_{a\in\mathcal N(\partialstruct)} W(a)\widehat Z\bigl(\kappa(\partialstruct\oplus a)\bigr) = \widehat Z\bigl(\kappa(\partialstruct)\bigr).$$
Thus the normalizing constant in each sampling step is precisely the
continuation weight of the current prefix, and the resulting conditional
probability agrees with \cref{eq:continuation-sampling-prob}.  Since
$Z(\emptyset)=\symwfomc(\sentence,n,\weight,\negweight)>0$, the first step
is well defined.  Moreover, a successor with zero continuation weight is
selected with probability zero, so every prefix reached by the algorithm
has a valid completion.

Let $N=n+\binom{n}{2}$, and fix a model $\mu$ of positive weight.  Let
$a_1,\ldots,a_N$ be its sequence of choices in the fixed sampling order,
let $\partialstruct_t=\partialstruct_{t-1}\oplus a_t$ with
$\partialstruct_0=\emptyset$, and let
$\xi_t=\kappa(\partialstruct_t)$.  
Then we can write $\Pr[\mu]$ as
\[
    \prod_{t=1}^{N}
    \frac{W(a_t)\widehat Z(\xi_t)}
         {\widehat Z(\xi_{t-1})}
    =
    \frac{\prod_{t=1}^{N}W(a_t)}
         {\widehat Z(\xi_0)}
    =
    \frac{\typeweight{\mu}}
         {\symwfomc(\sentence,n,\weight,\negweight)},
\]
where the second equality uses
$\widehat Z(\xi_N)=\widehat Z(\mathsf{model})=1$.
A model of zero weight receives probability zero at a choice whose local weight is zero.  
Hence \ourSampler{} samples exactly from the desired distribution.

Finally, the algorithm performs exactly $n$ 1-type sampling steps and
$\binom{n}{2}$ 2-table sampling steps.  Since $\sentence$ is fixed, the
numbers of candidate 1-types and compatible 2-tables are constants.  Each
candidate requires an $O(1)$ lifted-summary update and an $O(1)$ lookup of
$\widehat Z$, and sampling from the resulting constant-size distribution
also takes $O(1)$ time. 
The total sampling time is therefore $O(n^2)$.
\end{proof}

\begin{proof}[Proof of \cref{prop:preprocessing-correctness}]
The two nonregular summaries give the boundary values.  An invalid prefix
has no valid continuation, so
\[
  \widehat Z(\mathsf{invalid})=0=Z(\partialstruct).
\]
A prefix with summary $\mathsf{model}$ is a complete valid model and has
one empty continuation, so
\[
  \widehat Z(\mathsf{model})=1=Z(\partialstruct).
\]

We prove the claim for regular summaries by induction over the layers. 
Fix $\xi\in\mathfrak K_t$ and its arbitrary representative $\partialstruct_\xi$.
For every $a\in\mathcal N(\partialstruct_\xi)$, the successor summary
$\kappa(\partialstruct_\xi\oplus a)$ is either nonregular or belongs to
$\mathfrak K_{t+1}$.  In the former case its value is one of the boundary
values above; in the latter case its value is correct by the induction
hypothesis.
Therefore the update gives
\[
\begin{aligned}
  \widehat Z(\xi)
  &=
  \sum_{a\in\mathcal N(\partialstruct_\xi)}
  W(a)\,
  \widehat Z\bigl(
    \kappa(\partialstruct_\xi\oplus a)
  \bigr)\\
  &=
  \sum_{a\in\mathcal N(\partialstruct_\xi)}
  W(a)Z(\partialstruct_\xi\oplus a)\\
  &=
  Z(\partialstruct_\xi),
\end{aligned}
\]
where the last equality is
\cref{eq:continuation-weight-recursion}.  This argument starts at
$t=N-1$, whose successors are all nonregular, and proceeds down to
$t=0$.

Finally, let $\partialstruct$ be any regular prefix with
$\kappa(\partialstruct)=\xi$.  By
\cref{lem:summary-sufficiency},
\[
  Z(\partialstruct)
  =
  Z(\partialstruct_\xi)
  =
  \widehat Z(\xi).
\]
The exhaustive definition of the layers ensures that every regular successor of $\partialstruct$, including successors not produced by $\partialstruct_\xi$, occurs in the next layer and therefore has an entry
in $\widehat Z$.
Together with the two boundary cases, this proves the claim for every sampling prefix.
\end{proof}

\begin{proof}[Proof of \cref{prop:preprocessing-complexity}]
If $q=0$, there are no realizable 1-types, so
the only regular summary is the initial one and the claim is immediate.
Hence assume $q\ge1$.  
Since $\sentence$ is fixed, $q$, the number of realizable 1-types, and the number of compatible 2-tables for each pair of 1-types are constants.

We first count the possible summaries.  After $i<n$ 1-types have been
sampled, a regular type summary has the form
\[
  (\mathsf{type},i,\vecK),
  \qquad
  0\le i<n,
  \qquad
  |\vecK|=i.
\]
For fixed $i$, the number of state configurations is, by stars and bars,
\[
  \binom{i+q-1}{q-1}
  =
  O(n^{q-1}).
\]
Summing over the $n$ possible values of $i$ gives $O(n^q)$ type
summaries.

A regular table summary has the form
\[
  \left(
    \mathsf{table},
    i,
    j,
    s_j,
    \vecK^{\mathsf{pen}},
    \vecK^{\mathsf{pro}}
  \right),
\]
where
$1\le i<j\le n$,
$|\vecK^{\mathsf{pen}}|=i$,
and
$|\vecK^{\mathsf{pro}}|=j-i-1$.
For fixed $i$ and $j$, there are at most $q$ choices for the pivot
state and
\[
  \begin{aligned}
    \binom{i+q-1}{q-1}
    &=
    O(n^{q-1}),\\
    \binom{j-i+q-2}{q-1}
    &=
    O(n^{q-1})
  \end{aligned}
\]
choices for the pending and processed configurations, respectively.
Thus there are $O(n^{2q-2})$ table summaries for each pair $(i,j)$.
Since there are $O(n^2)$ such pairs, the total number of table summaries
is $O(n^{2q})$.  Adding the type summaries and the two special summaries
does not change this bound.

It remains to account for the work and storage per summary.
Although \cref{alg:preprocess} is stated using a representative prefix
$\partialstruct_\xi$, this complete prefix need not be materialized.
During the type stage, a transition is determined by the summary and
the candidate 1-type.  During the table stage, it additionally depends
only on the state of the current endpoint $i$ and, when a new pivot is
initialized, the state of the next pivot $j-1$.  Thus at most two
distinguished element states are required.

To construct the complete layers, the algorithm enumerates every state
assignment to these distinguished elements that is consistent with the
corresponding configurations, rather than expanding only one
representative.  There are at most $O(q^2)=O(1)$ such assignments.  For
each assignment, the number of candidate 1-types or compatible 2-tables
is constant, and the explicit update rules compute every successor
summary in $O(1)$ time.  Hence constructing all layers takes
$O(n^{2q})$ arithmetic operations.

For the backward sweep, fix one arbitrary consistent assignment for
each regular summary.  By \cref{lem:summary-sufficiency}, evaluating
\cref{eq:lifted-continuation-dp} with any representative realizing this
assignment gives the same lifted continuation weight.  Each summary
therefore requires $O(1)$ work and stores only $O(1)$ distinguished
states and one continuation weight. 
Therefore, the backward sweep uses $O(n^{2q})$ arithmetic operations, and the total space usage is $O(n^{2q})$.
\end{proof}

\section{\ctwo{} Sentences Used in Benchmarks}

We encode \textsc{2-regular graphs}, \textsc{4-colored graphs}, \textsc{function-no-fix} and \textsc{permutation-no-fix} with following \fotwo{} and \ctwo{} sentences.

    \begin{align*}
        \Gamma_{\mathrm{2-regular}} = \ 
        &\forall x: \neg E(x,x) \land   \\
        &\forall x \forall y: E(x,y) \Rightarrow E(y,x) \land \\
        &\forall x \exists^{=2} y: E(x,y) 
    \end{align*}
    \begin{align*}
        \Gamma_{\mathrm{4-color}}& =
        \forall x \forall y:
            E(x,y) \Rightarrow E(y,x) \land \\
        &\forall x:
            \operatorname{ExactOne}(R(x),G(x),B(x),Y(x)) \land \\
        &\forall x \forall y:
            E(x,y) \Rightarrow
            \bigwedge_{C\in\{R,G,B,Y\}}
            \neg(C(x)\land C(y)).\\
    \end{align*}
    \begin{align*}
        \Gamma_{\mathrm{func}} = \ 
        &\forall x:\ \neg func(x,x) \land \\
        &\forall x:\ \exists_{=1} y:\ func(x,y). \\
    \end{align*}
    \begin{align*}
        \Gamma_{\mathrm{perm}} = \ 
        &\forall x:\ \neg perm(x,x) \land \\
        &\forall x:\ \exists_{=1} y:\ perm(x,y) \land \\
        &\forall y:\ \exists_{=1} x:\ perm(x,y). \\
     \end{align*}

We represent \textsc{deskmate} and \textsc{friends-smokers} using Markov logic networks defined by the following rules:

    \begin{align*}
    \Psi_{\mathrm{deskmate}} = \{
    &\infty,\ \neg mate(X,X), \\
    &\infty,\ \neg fr(X,X), \\
    &\infty,\ mate(X,Y) \Rightarrow mate(Y,X), \\
    &\infty,\ \exists_{=1} Y:\ mate(X,Y), \\
    &\infty,\ \exists_{=1} X:\ mate(X,Y), \\
    &1,\ mate(X,Y) \Rightarrow fr(X,Y)\ \}.\\[2ex]
    \Psi_{\mathrm{fs}} = \{
    &\infty,\ \neg fr(X,X), \\
    &\infty,\ fr(X,Y) \Rightarrow fr(Y,X), \\
    &2.7,\ fr(X,Y)\land smk(X) \Rightarrow smk(Y)\ \}.
    \end{align*}

For \textsc{facility-location problem}, we use following sentence where $m$ is half the domain size:   
     \begin{align*}
        \Gamma_{\mathrm{fac}} = 
        &\forall x: \bigl(F(x)\lor C(x)\bigr)\land
        \forall x:\neg\bigl(F(x)\land C(x)\bigr)\land\\
        &\forall x\forall y:\bigl(S(x,y)\to C(x)\land F(y)\bigr)\land\\
        &\forall x:\bigl(C(x)\leftrightarrow \exists^{=2}y:S(x,y)\bigr)\land\\
        &\forall y:\bigl(F(y)\leftrightarrow \exists^{=2}x:S(x,y)\bigr)\land\\
        &\exists^{=m}x:F(x).
    \end{align*}

The \textsc{Stable Marriage Problem} $\Gamma_{\mathrm{stm}}$ seeks a stable one-to-one matching between two equally sized sets of agents, ensuring that no two agents prefer each other over their assigned partners. Similarly, the \textsc{Stable Roommates Problem} $\Gamma_{\mathrm{str}}$ seeks a stable pairing within a single pool of an even number of agents under the same stability condition. The benchmark includes Stable Marriage instances with 4 or 5 agent types (e.g., 3 male types and 2 female types) and Stable Roommates instances with 3 or 4 agent types. All agents of the same type share identical preference orders. The authors of the matching encoding~\citep{kuula2026first} provided the script we used to generate the benchmark sentences.

We use an example (stable marriage, 4-types, 20 agents) to explain the encoding of stable matching problem.

This encoding enforces the following constraints: 
\begin{enumerate} 
\item Each agent must belong to exactly one relationship type (such as $AC$);
\item Each agent must be paired with exactly one other agent (denoted by $p(x,y)$);
\item Self-pairing is prohibited.
\item If two agents are paired (such as $AC$), they must belong to the two categories corresponding to that relationship type ($A$ and $C$); 
\item An agent of a given category (such as $A$ or $C$) must participate in a relationship type involving that category (such as $AC$);
\item Initial category of each agent is explicitly assigned with unary evidence.
\end{enumerate} 

\begingroup
\allowdisplaybreaks[4]
\begin{align*}
&\Gamma_{\mathrm{stm}} = \\
&\forall x:\bigl(AC(x) \lor AD(x) \lor BC(x) \lor BD(x)\bigr) \land \\
&\forall x:\bigl(\neg AC(x) \lor \neg AD(x)\bigr) \land \\
&\forall x:\bigl(\neg AC(x) \lor \neg BC(x)\bigr) \land \\
&\forall x:\bigl(\neg AC(x) \lor \neg BD(x)\bigr) \land \\
&\forall x:\bigl(\neg AD(x) \lor \neg BC(x)\bigr) \land \\
&\forall x:\bigl(\neg AD(x) \lor \neg BD(x)\bigr) \land \\
&\forall x:\bigl(\neg BC(x) \lor \neg BD(x)\bigr) \land \\
&\forall x \forall y:\bigl(\neg AC(x) \lor \neg BD(y) \lor p(x,y)\bigr) \land \\
&\forall x \forall y:\bigl(p(x,y) \Rightarrow p(y,x)\bigr) \land \\
&\forall x:\exists^{=1} y: p(x,y) \land \\
&\forall x:\neg p(x,x) \land \\
&\forall x \forall y:\bigl(\neg p(x,y) \lor \neg AC(x) \lor AC(y)\bigr) \land \\
&\forall x \forall y:\bigl(\neg p(x,y) \lor \neg AD(x) \lor AD(y)\bigr) \land \\
&\forall x \forall y:\bigl(\neg p(x,y) \lor \neg BC(x) \lor BC(y)\bigr) \land \\
&\forall x \forall y:\bigl(\neg p(x,y) \lor \neg BD(x) \lor BD(y)\bigr) \land \\
&\forall x \forall y:\bigl(\neg p(x,y) \lor \neg AC(x) \lor \neg A(x) \lor \neg A(y)\bigr) \land \\
&\forall x \forall y:\bigl(\neg p(x,y) \lor \neg AC(x) \lor \neg C(x) \lor \neg C(y)\bigr) \land \\
&\forall x \forall y:\bigl(\neg p(x,y) \lor \neg AD(x) \lor \neg A(x) \lor \neg A(y)\bigr) \land \\
&\forall x \forall y:\bigl(\neg p(x,y) \lor \neg AD(x) \lor \neg D(x) \lor \neg D(y)\bigr) \land \\
&\forall x \forall y:\bigl(\neg p(x,y) \lor \neg BC(x) \lor \neg B(x) \lor \neg B(y)\bigr) \land \\
&\forall x \forall y:\bigl(\neg p(x,y) \lor \neg BC(x) \lor \neg C(x) \lor \neg C(y)\bigr) \land \\
&\forall x \forall y:\bigl(\neg p(x,y) \lor \neg BD(x) \lor \neg B(x) \lor \neg B(y)\bigr) \land \\
&\forall x \forall y:\bigl(\neg p(x,y) \lor \neg BD(x) \lor \neg D(x) \lor \neg D(y)\bigr) \land \\
&\forall x:\bigl(\neg A(x) \lor AC(x) \lor AD(x)\bigr) \land \\
&\forall x:\bigl(\neg AC(x) \lor A(x) \lor C(x)\bigr) \land \\
&\forall x:\bigl(\neg AD(x) \lor A(x) \lor D(x)\bigr) \land \\
&\forall x:\bigl(\neg B(x) \lor BC(x) \lor BD(x)\bigr) \land \\
&\forall x:\bigl(\neg BC(x) \lor B(x) \lor C(x)\bigr) \land \\
&\forall x:\bigl(\neg BD(x) \lor B(x) \lor D(x)\bigr) \land \\
&\forall x:\bigl(\neg C(x) \lor AC(x) \lor BC(x)\bigr) \land \\
&\forall x:\bigl(\neg D(x) \lor AD(x) \lor BD(x)\bigr) \land \\
&\forall x:\bigl(\neg A(x) \lor \neg B(x)\bigr) \land \\
&\forall x:\bigl(\neg A(x) \lor \neg C(x)\bigr) \land \\
&\forall x:\bigl(\neg A(x) \lor \neg D(x)\bigr) \land \\
&\forall x:\bigl(\neg B(x) \lor \neg C(x)\bigr) \land \\
&\forall x:\bigl(\neg B(x) \lor \neg D(x)\bigr) \land \\
&\forall x:\bigl(\neg C(x) \lor \neg D(x)\bigr)
\end{align*}
\endgroup

\begin{align*}
\text{Facts} = \{ &A(a_{0}), A(a_{1}), A(a_{2}), A(a_{3}), A(a_{4}), \\
                  &B(a_{5}), B(a_{6}), B(a_{7}), B(a_{8}), B(a_{9}), \\
                  &C(a_{10}), C(a_{11}), C(a_{12}), C(a_{13}), C(a_{14}), \\
                  &D(a_{15}), D(a_{16}), D(a_{17}), D(a_{18}), D(a_{19}) \}
\end{align*}

For this instance, agents of category $B$ prefer $C$ to $D$, and agents of category $C$ prefer $B$ to $A$. If an $AC$ match and a $BD$ match coexisted, their $C$ and $B$ agents would form a blocking pair. The clause $AC(x)\land BD(y)\to p(x,y)$ excludes this case because partners must share a relationship type. Thus $p(x,y)$ would force $AC(y)$, contradicting $BD(y)$.

\section{Supplementary Experimental Results}
\label{app:supplementary-experiments}

For rational literal weights, continuation weights are computed with FLINT rational or polynomial arithmetic. Alias draws use arbitrary-precision integer thresholds. The reported runtimes include the cost of this arithmetic. KUS samples satisfying assignments of a general propositional CNF uniformly. Its preprocessing includes compilation, parsing and model counting on the pregenerated CNF. For KUS, the cost per sample depends on the compiled circuit traversed. Missing KUS results in Fig.~\ref{fig:experiments} were due to d-DNNF compilation timeouts; no separate memory cap was imposed.

While \oldwms{} requires repeatedly invoking the \wfomc{} oracle during sampling, \ourSampler{} reuses the continuation weights computed during preprocessing. Friends--smokers and 4-color have no existential quantifiers, so \oldwms{} avoids the additional counting overhead from Skolemizing them. \oldwms{} fails to run the facility-location problem even on small domain sizes. Since repeated \wfomc{} calls make \oldwms{} time out even for one sample on small matching instances, we restrict the comparison to \ourSampler{} and KUS.

For comparison with direct rejection sampling, an independent-edge proposal $G(12,2/11)$ has expected degree two. Only $34{,}944{,}085(2/11)^{12}(9/11)^{54}\approx 8.97\times10^{-7}$ of its mass is on 2-regular graphs, or about 1.11 million proposals per accepted sample.

\paragraph{Effect of batch size.}
We also ran \ourSampler{} and KUS once per instance at each batch size $k\in\{1,10,100,1000\}$. Both methods completed all four batch sizes on 48 instances. We compare the 37 unit-weight instances, where both methods sample from the same uniform distribution. The other 11 instances are weighted MLNs (six \textsc{deskmate} and five \textsc{friends-smokers}), for which KUS samples the CNF encoding uniformly. Table~\ref{tab:batch-size} separates sampling a whole batch from the total time including preprocessing in the same run. Including preprocessing, \ourSampler{} is faster at all four batch sizes on 15 instances and KUS on 10. On the remaining 12 instances, KUS becomes faster as batch size increases, in seven cases between 10 and 100 draws and in five between 100 and 1,000. On \textsc{function-no-fix} at $n=50$, for example, the totals are 0.296 versus 0.591 seconds at 100 draws and 1.302 versus 1.118 seconds at 1,000 draws (\ourSampler{} versus KUS).

\begin{table}[ht]
  \centering
  \begin{tabular}{@{}lrrrr@{}}
    \toprule
    Batch size & 1 & 10 & 100 & 1,000 \\
    \midrule
    Sampling only & 33 & 19 & 2 & 1 \\
    Preprocessing + sampling & 27 & 27 & 20 & 15 \\
    \bottomrule
  \end{tabular}
  \caption{Number of the 37 paired unit-weight instances on which \ourSampler{} took less time than KUS.}
  \label{tab:batch-size}
\end{table}

\paragraph{Preprocessing footprint.}
Of the 85 distinct instances completed by \ourSampler{}, Table~\ref{tab:preprocessing-footprint} reports the largest measured domain in each family. Many elements with the same type and residual requirements can share continuations. On 4-type Stable Roommates, raising $n$ from 12 to 20 increases stored entries from 330,900 to 19,757,408 and preprocessing from 2.89 to 166.22 seconds, while KUS reports 678 and 4,001 circuit nodes. On 2-regular graphs at $n=12$, \ourSampler{} stores just 315 entries, while KUS reports about 19 million nodes.

\begin{table}[ht]
  \centering
  \begin{tabular}{@{}lrrr@{}}
    \toprule
    Family & $n$ & Entries & RSS (MB) \\
    \midrule
    2-regular             & 50 &      4,533 &     60 \\
    4-color               & 50 &  1,780,875 &    957 \\
    Function-no-fix       & 50 &     30,874 &     75 \\
    Permutation-no-fix    & 50 &      1,209 &     58 \\
    Deskmate              & 50 &        323 &     61 \\
    Friends--smokers      & 50 &      5,300 &     90 \\
    Facility location     & 22 &  4,918,307 &  3,668 \\
    Marriage (4 types)    & 48 &     82,959 &    120 \\
    Marriage (5 types)    & 32 &  1,069,125 &  1,038 \\
    Roommates (3 types)   & 42 & 21,349,962 & 13,483 \\
    Roommates (4 types)   & 20 & 19,757,408 & 19,117 \\
    \bottomrule
  \end{tabular}
  \caption{\ourSampler{} at the largest recorded $n$ in each family, using the runs with 1,000 draws. Entries sum the stored states and entries in the $g$ and $h$ tables. RSS is the peak resident set size of the process.}
  \label{tab:preprocessing-footprint}
\end{table}
\end{document}